\documentclass[sigconf,nonacm]{acmart}

\setcopyright{none}
\usepackage{xspace}
\usepackage{rotating}
\usepackage{multirow}
\usepackage{nicefrac}
\usepackage{subcaption}
\usepackage{placeins}
\usepackage{float}

\usepackage{amsmath,amsfonts,bm}

\def\eqref#1{equation~\ref{#1}}
\def\1{\bm{1}}

\DeclareMathAlphabet{\mathsfit}{\encodingdefault}{\sfdefault}{m}{sl}
\SetMathAlphabet{\mathsfit}{bold}{\encodingdefault}{\sfdefault}{bx}{n}

\newif\ifshowchanges
\showchangestrue
\definecolor{revisionblue}{RGB}{0,59,184}

\newcommand{\method}{\textsc{CVGR}\textsuperscript{2}~}
\newcommand{\methodsum}{\textsc{CVGR}\textsuperscript{2}\textsc{-SUM~}}
\newcommand{\SthreeRec}{S\textsuperscript{3}-Rec}
\graphicspath{{figures/}{figure/}}

\title{Exploiting Complementary Item Information for Generative Recommendation}

\author{Zhongjin Zhang}
\affiliation{%
  \institution{Central South University}
  \city{Changsha}
  \country{China}
}
\email{zhongjin2001@gmail.com}

\author{Cong Fu}
\affiliation{%
  \institution{Independent Researcher}
  \country{Singapore}
}
\email{fc731097343@gmail.com}

\author{Jiazhi Xia}
\authornote{Corresponding author}
\affiliation{%
  \institution{Central South University}
  \city{Changsha}
  \country{China}
}
\email{xiajiazhi@csu.edu.cn}

\begin{document}

\begin{abstract}
Semantic IDs (SIDs) compress continuous item representations into discrete codes for generative recommendation. However, relying solely on a single SID limits the information available for prediction in two respects: a single SID space struggles to capture diverse item relationships, and quantization obscures fine-grained item information. To address these limitations, we introduce multiple independently constructed SID views to capture different types of item relationships and dense representations to supplement information lost during quantization. Yet richer input information does not necessarily translate into better recommendation performance. We propose \textsc{CVGR}\textsuperscript{2}, a Complementary-View Generative Recommendation and Re-Ranking framework that jointly models multiple SID views through interleaved temporal-view interaction while retaining independent prediction spaces and incorporating dense refinement. Its reranker further exploits multi-view predictions by combining generation evidence with directly learned item-level relevance. In both generation and re-ranking, we observe that joint training may favor readily exploitable signals, limiting the utilization of other complementary pathways. To mitigate this issue, we introduce Learn-Before-Fuse (LBF), a training strategy that first establishes complementary predictive capabilities before introducing more readily exploitable signals for refinement. Extensive controlled experiments demonstrate the benefits of multi-view modeling, dense refinement, history-aware re-ranking, and LBF. Across ten public datasets, \textsc{CVGR}\textsuperscript{2} improves mean Recall@10 by 23.06\% over the strongest baseline.
Code is available at \url{https://github.com/FuCongResearchSquad/CVGR2}.
\end{abstract}

\maketitle

\section{Introduction}
\label{sec:intro}
% V3
Semantic-ID-based generative recommendation (GR)~\citep{tiger} has emerged as a promising recommendation paradigm that represents each item as a sequence of discrete tokens and formulates next-item prediction as autoregressive generation. Semantic IDs (SIDs) are typically obtained by quantizing continuous item representations, such that items with similar representations are more likely to share code tokens or prefixes. Beyond serving as item identifiers, SIDs organize items in a structured discrete space, allowing generative models to exploit the underlying relationships among items. When SIDs serve as the sole representation of items, effective generation depends in large part on how well they preserve recommendation-relevant item information.

However, representing each item solely by a single SID limits the information available for generative recommendation in two respects. \textbf{(i) Limited relational expressiveness.} Recommendation-relevant item relationships are inherently multifaceted, and different types of relationships may imply substantially different or even conflicting notions of item similarity~\citep{eager,mgr,penha2025semantic}. For example, a smartphone and a phone case can be semantically dissimilar but behaviorally related, whereas two semantically similar smartphones may exhibit different collaborative patterns. A single SID space, even when constructed from multiple information sources, must accommodate these potentially divergent relationships within a unified discrete organization, making it difficult to fully preserve their diversity. \textbf{(ii) Loss of fine-grained item information.} Quantization provides a compact representation of the underlying item space but inevitably discards part of the continuous information~\citep{liger}. Consequently, relying solely on SIDs leaves part of the fine-grained item information inaccessible during generation.

To address these limitations, we seek to enrich the information available for generation rather than encoding all item information into a single SID space. Specifically, we introduce independently constructed SID views to capture diverse item relationships and dense item representations to supplement the fine-grained information lost during quantization. However, richer input information does not necessarily translate into better recommendation performance. This raises a key research question: \emph{How can complementary item information be effectively utilized in generative recommendation?} We propose \textsc{CVGR}\textsuperscript{2}, a \emph{Complementary-View Generative Recommendation and Re-Ranking} framework that addresses this question through its model architecture and training strategy.

% For candidate generation, effectively utilizing multiple SID views requires both modeling user interaction sequences within each view and capturing interactions across views. We therefore develop an \emph{Interleaved Temporal-View (ITV) encoder} that alternates between these two modeling processes. Each view is equipped with a separate autoregressive decoder, allowing items to be independently retrieved from different relational perspectives. Dense item representations are further incorporated as residual refinement of the SID inputs to supplement fine-grained item information. 

For candidate generation, we aim to exploit the complementary information across SID views while preserving the distinct relational structure of each view. We therefore develop an \emph{Interleaved Temporal-View (ITV) encoder} that alternates between modeling user interaction sequences within each view and exchanging information across views. Each view retains its own autoregressive decoder and prediction space, allowing items to be independently retrieved from different relational perspectives. Dense item representations are further incorporated as residual refinement of the SID inputs to supplement fine-grained item information.
% The resulting multi-view predictions offer broader candidate coverage and diverse predictive evidence for re-ranking. To better exploit these predictions, we develop a \emph{history-aware reranker} that complements multi-view generation evidence with directly learned relevance between user histories and candidate items, enabling more informed ranking over the candidate union.

The resulting multi-view predictions broaden candidate coverage and provide diverse predictive evidence for re-ranking. However, simply aggregating decoder scores tends to favor candidates supported by more views, overlooking relevant items retrieved by only a subset of the decoders. Yet the ability to retrieve relevant items that other views miss is a key benefit of multi-view generation. We therefore develop a history-aware reranker that combines multi-view generation evidence with directly learned relevance between user histories and candidate items, allowing relevant candidates to be identified even when support from SID decoders is sparse.

Although the proposed architecture enables information integration, joint training does not necessarily exploit the complementary value of different information sources. When learning from multiple sources, models tend to favor signals that can quickly reduce training loss, potentially leaving other complementary pathways undertrained. We observe this imbalance in both generation and re-ranking, where pretrained dense representations and evidence from trained SID decoders already contain useful predictive information and can therefore dominate early training. To address this imbalance, we propose Learn-Before-Fuse (LBF), a training strategy that delays the introduction of easily exploitable signals to encourage the learning of complementary information. Specifically, we jointly train the multi-view SID predictors before introducing dense refinement, and learn history-conditioned item-level relevance before incorporating decoder evidence.

\noindent\textbf{Contributions.}
\textbf{(1)} We propose \textsc{CVGR}\textsuperscript{2}, a generative recommendation framework that exploits complementary item information through cross-view interaction, independent SID generation, dense refinement, and history-aware re-ranking.
\textbf{(2)} We introduce Learn-Before-Fuse (LBF), a training strategy that delays the introduction of readily exploitable signals to allow complementary predictive pathways to develop in both generation and re-ranking.
\textbf{(3)} Extensive experiments across ten public datasets demonstrate the effectiveness of \method, which improves mean Recall@10 by 23.06\% over the strongest evaluated baseline. Further controlled experiments and analyses examine the benefits of multi-view modeling, dense refinement, complementary ranking evidence, and staged fusion.

\section{\method}
\label{sec:method}

\subsection{Complementary Item Information}
\label{sec:overview}

\begin{figure*}[t]
    \centering
    \includegraphics[width=\textwidth]{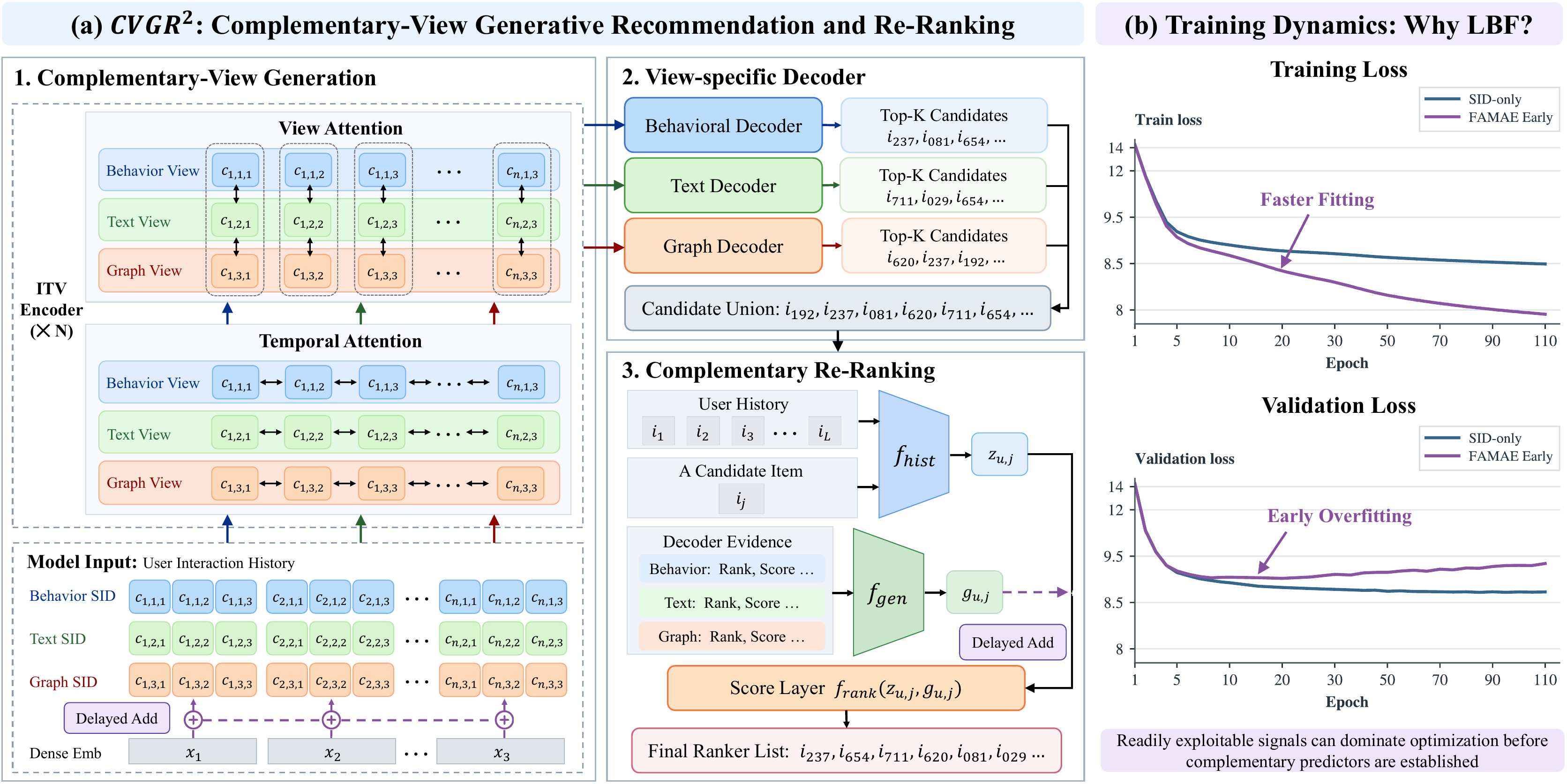}
    \caption{
    Overview of \method and the motivation for Learn-Before-Fuse.
    \textbf{(a)} \method combines multiple SID views for autoregressive generation,
    dense residual refinement, and history-aware item-level re-ranking.
    \textbf{(b)} When an already-learned recommendation-oriented dense representation
    is introduced from the start, training loss decreases much faster than in
    SID-only training, while validation loss turns upward early; SID-only training
    continues to reduce training and validation losses together.
    }
    \label{fig:framework}
\end{figure*}

Given a user $u$ with a chronologically ordered interaction history $\mathcal{H}_u=[i_1,\ldots,i_L]$, our goal is to predict the next item $i^{+}\in\mathcal{I}$. SID-based generative recommendation represents each item with a sequence of discrete tokens and predicts the target SID autoregressively. To provide richer information for next-item prediction, we use multiple SID views together with dense item representations. 
Figure~\ref{fig:framework}(a) illustrates how \method utilizes multiple SID views and dense representations for generation and re-ranking.

\paragraph{Multi-view SIDs.}
Different item representations can induce different similarity and neighborhood structures over the same item set. Quantizing each representation independently allows the resulting SID view to retain its corresponding coarse relational structure. For each view $v\in\mathcal{V}$, let $x_i^{(v)}$ denote an item representation learned under a view-specific objective. We independently apply the GAOQ quantizer of ReSID~\citep{resid} to each representation space and obtain
\begin{equation}
\label{eq:multiview_sid}
    \mathrm{SID}^{(v)}(i)
    =
    [c_{i,v,1},\ldots,c_{i,v,S}],
\end{equation}
where each view has an independent codebook. Here, $S$ denotes the SID length, and $c_{i,v,s}$ denotes the token at slot $s$ in view $v$. The resulting SIDs provide separate prediction spaces with distinct inductive biases for next-item prediction, without requiring different item relationships to be compressed into a single SID space. The concrete representation families used in our experiments are described in Section~\ref{sec:exp_setup}.

\paragraph{Dense item representations.}
Quantization also obscures part of the fine-grained information retained in the continuous representation. We therefore keep a dense item representation as a residual information pathway: the SID views provide structured discrete prediction spaces, while the dense representation supplies continuous item information that is not directly accessible through the quantized codes. Together, these two forms of complementarity enrich next-item prediction beyond a single quantized view.

\subsection{Complementary-View Generation}
\label{sec:generator}

\paragraph{Interleaved temporal--view modeling.}
Jointly modeling multiple SID views requires the model to capture temporal dependencies within each view while exchanging information across views. Directly collapsing all views may obscure their individual structures, whereas processing them independently prevents cross-view interaction. We therefore design an \emph{Interleaved Temporal-View (ITV) Encoder} that alternates Temporal Attention and View Attention.

For a history of length $L$, we expand each item into its $S$ SID tokens and arrange the resulting representations as $H^{(0)}\in\mathbb{R}^{T\times V\times d}$, where $T=LS$ follows the chronological item order and SID-slot order, $V=|\mathcal{V}|$, and $d$ is the hidden dimension. The ITV Encoder contains $N$ Transformer layers and alternates the two attention operations:
\begin{equation}
\label{eq:itv}
    \begin{aligned}
    H^{(\ell+1)}
    &=
    \mathcal{A}^{(\ell)}_{a_\ell}\!\left(H^{(\ell)}\right),
    \\
    a_\ell&\in\{\mathrm{temporal},\mathrm{view}\}
    \ \text{alternates with }\ell.
    \end{aligned}
\end{equation}
Here, $\mathcal{A}^{(\ell)}_{\mathrm{temporal}}$ is applied independently within each view to model the SID sequence over the interaction history, whereas $\mathcal{A}^{(\ell)}_{\mathrm{view}}$ exchanges information among views at the same historical position and SID slot. This alternation preserves a separate representation stream for each SID view while progressively incorporating cross-view information. Since the interaction takes place between hidden representations rather than SID tokens themselves, the views do not need to share codebooks or token semantics.

\paragraph{View-specific generation.}
The final ITV representations are passed to view-specific autoregressive decoders. Although the SID views exchange information during encoding, their target SIDs are generated independently, allowing each decoder to retrieve relevant items without requiring successful predictions from other views. Decoder $D_v$ predicts the target SID in the corresponding code space, and the generation objective remains the sum of the standard view-specific autoregressive losses:
\begin{equation}
\label{eq:gen_loss}
    \begin{aligned}
    \mathcal{L}^{(v)}_{\mathrm{gen}}
    &=
    -\sum_{s=1}^{S}
    \log p_v\!\left(
        c_{i^{+},v,s}
        \mid
        c_{i^{+},v,<s},
        H^{(N)}_{:,v,:}
    \right),
    \\
    \mathcal{L}_{\mathrm{gen}}
    &=
    \sum_{v\in\mathcal{V}}
    \mathcal{L}^{(v)}_{\mathrm{gen}}.
    \end{aligned}
\end{equation}

\paragraph{Dense residual refinement.}
Although the SID views preserve coarse structures from multiple relational spaces, quantization still removes part of the continuous item information. Let $x_i\in\mathbb{R}^{d_x}$ denote the dense representation of item $i$, and let $e^{\mathrm{disc}}_{i,v,s}$ denote its discrete input embedding in view $v$ at SID slot $s$. We inject the dense information additively:
\begin{equation}
\label{eq:dense_residual}
    h_{i,v,s}
    =
    e^{\mathrm{disc}}_{i,v,s}
    +
    r_{i,s},
    \qquad
    r_{i,s}
    =
    P_s(x_i),
\end{equation}
where $P_s:\mathbb{R}^{d_x}\rightarrow\mathbb{R}^{d}$ is a slot-specific projection and $r_{i,s}$ is shared across SID views. The resulting representations $h_{i,v,s}$ are used to construct the ITV encoder input $H^{(0)}$. The SID pathway remains the structured base for autoregressive prediction, while the dense residual supplies continuous item information obscured by quantization.

\subsection{Complementary Re-Ranking}
\label{sec:reranker}

\paragraph{Complementary ranking views.}
The view-specific decoders retrieve items from different relational perspectives, providing complementary candidate sets and diverse predictive evidence for re-ranking. Let $\mathcal{C}_u^{(v)}$ denote the candidate set retrieved by decoder $D_v$. Their union $\mathcal{C}_u=\bigcup_{v\in\mathcal{V}}\mathcal{C}_u^{(v)}$ broadens candidate coverage and increases the potential for improving final recommendation performance. Each decoder returns candidate items together with autoregressive probabilities and beam-search statistics; aggregating these outputs yields an SID-based matching view of item relevance. However, this view is inherited from SID decomposition and generation rather than learned directly for item-level ranking. Relying solely on such evidence may not fully exploit the broader candidate coverage. We therefore introduce a second ranking view that directly models history-conditioned item-level relevance.

For each generated candidate $j$, a history encoder uses the continuous item representations to encode the candidate together with the user's interaction history:
\begin{equation}
\label{eq:hist_repr}
    z_{u,j}
    =
    f_{\mathrm{hist}}(\mathcal{H}_u,j).
\end{equation}
This representation provides a direct item-level ranking signal without relying on SID decoding.

\paragraph{Ranking fusion.}
Let $f_{u,j}$ collect the SID-decoder evidence for candidate $j$, including view-specific generation scores and ranks together with cross-view support and uncertainty information, and let $g_{u,j}=f_{\mathrm{gen}}(f_{u,j})$ denote its encoded representation. The final ranking function combines the direct item-level representation and the SID-based matching evidence:
\begin{equation}
\label{eq:rerank_score}
    s(u,j)
    =
    f_{\mathrm{rank}}(z_{u,j},g_{u,j}).
\end{equation}
The reranker is optimized over the candidate union $\mathcal{C}_u$ using a standard listwise ranking objective; implementation details are provided in Appendix~\ref{sec:appendix_implement}.

\subsection{Learn-Before-Fuse}
\label{sec:lbf}

The architecture described above enables the integration of complementary information, but joint training does not guarantee complementary predictive capability. Different pathways may differ substantially in how easily they can reduce training loss. During joint training, models tend to favor readily exploitable signals, potentially limiting the learning of other complementary pathways~\citep{wang2020gradientblending,wu2022greedy,peng2022ogm}. This is particularly relevant when some signals already contain useful predictive information, while other predictive capabilities remain to be established.

Figure~\ref{fig:framework}(b) gives a representative example: an already-learned item-level collaborative representation rapidly lowers training loss when exposed from the beginning, but this faster fitting does not translate into continued validation improvement. This motivates \emph{Learn-Before-Fuse (LBF)}. When complementary pathways differ substantially in how readily they can be exploited, LBF first establishes the predictive capabilities that remain to be learned and then introduces the more readily exploitable signals for refinement.

\paragraph{LBF for generation.}
At the start of GR training, the SID predictors need to learn how user interaction histories map to target SID sequences, whereas pretrained dense representations already encode item relationships that may be readily exploited during training. LBF therefore learns the SID predictors jointly and activates dense refinement only after the multi-view SID predictor is established.

\paragraph{LBF for re-ranking.}
History-conditioned item-level relevance must be learned from scratch, whereas the matching evidence from the trained SID decoders already provides readily available predictive information. LBF first establishes the item-level ranker, then introduces the SID-based matching pathway for refinement.

\section{Experiments}
\label{sec:experiments}

Our experiments address four research questions.
\textbf{RQ1}: How does \method compare with strong sequential and SID-based generative recommenders?
\textbf{RQ2}: Do different SID views provide complementary predictive evidence, and how does ITV improve their joint modeling?
\textbf{RQ3}: Can dense representations provide additional predictive value beyond multi-view SIDs, and does LBF improve their utilization?
\textbf{RQ4}: Are history-conditioned item-level relevance and SID-based matching evidence complementary ranking views, and does LBF improve their fusion?

\subsection{Experimental Settings}
\label{sec:setup}
\label{sec:exp_setup}

\textbf{Data and protocol.}
We conduct experiments on ten datasets of the Amazon Reviews 2023 benchmark~\citep{amazonreviews2023}: \textit{Musical Instruments} (MI), \textit{Video Games} (VG), \textit{Industrial \& Scientific} (IS), \textit{Baby Products} (BP), \textit{Arts, Crafts \& Sewing} (ACS), \textit{Sports \& Outdoors} (SO), \textit{Toys \& Games} (TG), \textit{Health \& Household} (HH), \textit{Beauty \& Personal Care} (BPC), and \textit{Books} (BK).
We follow the preprocessing and sequential evaluation protocol of ReSID~\citep{resid}.
For each user, interactions are chronologically ordered, with the last interaction used for testing and the penultimate interaction for validation.
Dataset statistics and preprocessing details are provided in Appendix~\ref{sec:appendix_dataset}.

\textbf{Representation instantiation.}
We instantiate three SID views using FAMAE behavioral representations~\citep{resid}, Sentence-T5 textual representations~\citep{sentencet5}, and Node2Vec graph representations~\citep{node2vec}, each independently quantized with GAOQ.
The final generator uses graph-based dense refinement, and the history-aware reranker uses frozen text-based item representations.
Construction and optimization details are provided in Appendices~\ref{app:method_details} and~\ref{sec:appendix_implement}. 
Additional experiments with alternative representation
learners and quantizers are reported in
Appendix~\ref{app:component_substitution}.

\textbf{Compared methods.}
We compare against two categories of baselines.
\emph{(i) Item-ID-based sequential recommenders:} HGN~\citep{hgn}, SASRec~\citep{sasrec}, BERT4Rec~\citep{bert4rec}, and S$^3$-Rec~\citep{s3rec}.
For a fair comparison, all sequential baselines are augmented with item-side information.
\emph{(ii) SID-based generative recommenders:} TIGER~\citep{tiger}, LETTER~\citep{letter}, EAGER~\citep{eager}, ETEGRec~\citep{etegrec}, ReSID~\citep{resid}, and LIGER~\citep{liger}.
We use \methodsum for the generator-only variant ranked by SumProb and \method for the complete framework with history-aware re-ranking.
Detailed baseline descriptions are provided in Appendix~\ref{sec:appendix_baseline}.

\textbf{Evaluation and implementation.}
We report Recall@$K$ and NDCG@$K$ for $K\in\{5,10\}$.
All test results are obtained from checkpoints selected exclusively on validation data.
Evaluation and implementation details are provided in Appendix~\ref{sec:appendix_implement}.

\subsection{Overall Performance}
\label{sec:overall}

\begin{table*}[t]
    \centering
    \caption{
    Overall R@10 performance (\%) on ten datasets from Amazon Reviews 2023.
    All sequential baselines use item's side-information.
    Avg. Gain denotes the relative improvement of \method over each method
    in terms of mean R@10 across the ten datasets.
    The best result in each dataset is in \textbf{bold}, and the second-best is \underline{underlined}.
    }
    \label{tab:overall}
    \scriptsize
    \setlength{\tabcolsep}{3.4pt}
    \renewcommand{\arraystretch}{1.08}
    \resizebox{\textwidth}{!}{
    \begin{tabular}{@{}l*{10}{r}r@{}}
        \toprule
        Method
        & MI & VG & IS & BP & ACS & SO & TG & HH & BPC & BK
        & Avg. Gain \\
        \midrule

        HGN
        & 4.6886 & 5.4091 & 3.2148 & 2.7780 & 2.7142
        & 1.9707 & 1.9291 & 2.0159 & 2.1948 & 3.9676
        & +104.64\% \\

        SASRec
        & 6.3905 & 9.1364 & 5.3782 & 4.2475 & 4.6368
        & 3.1899 & 4.0110 & 2.8745 & 3.3985 & 6.2910
        & +27.53\% \\

        BERT4Rec
        & 6.1357 & 8.7932 & 4.8756 & 3.8952 & 4.3878
        & 2.8641 & 3.5623 & 2.7350 & 3.1184 & 5.6425
        & +37.36\% \\

        \SthreeRec
        & 6.1085 & 8.4322 & 4.4140 & 3.8595 & 4.2022
        & 2.9693 & 3.3820 & 2.7416 & 3.2168 & 6.3910
        & +38.24\% \\

        \midrule

        TIGER
        & 5.9190 & 8.8383 & 4.6028 & 4.0583 & 4.4620
        & 2.7946 & 3.2183 & 2.7617 & 2.9882 & 4.0820
        & +44.53\% \\

        LETTER
        & 6.2282 & 9.1442 & 4.8166 & 4.1582 & 4.6396
        & 2.8844 & 3.4012 & 2.7704 & 3.1513 & 4.5707
        & +38.09\% \\

        EAGER
        & 5.2274 & 8.6333 & 4.0567 & 3.3053 & 3.7491
        & 2.3618 & 2.8914 & 2.2323 & 2.6510 & 4.9719
        & +57.68\% \\

        ETEGRec
        & 5.7880 & 8.6875 & 3.9300 & 3.6881 & 3.8885
        & 2.3611 & 2.6966 & 2.2890 & 2.7418 & 2.8423
        & +62.41\% \\

        LIGER
        & 6.6107 & 9.6052 & 4.9808 & 4.1988 & 4.3261
        & 2.8716 & 3.4089 & 2.3489 & 3.0058 & 2.5024
        & +44.09\% \\

        ReSID
        & 6.4465 & 9.2664 & 5.1173 & 4.4072 & 4.8498
        & 3.2309 & 3.9247 & 3.1703 & 3.5733 & 7.3707
        & +23.06\% \\

        \midrule

        \methodsum
        & \textbf{6.9530}
        & \underline{9.9313}
        & \textbf{5.4181}
        & \underline{4.7149}
        & \underline{5.3648}
        & \underline{3.5769}
        & \underline{4.5406}
        & \underline{3.3861}
        & \underline{3.9225}
        & \underline{8.6569}
        & +11.92\% \\

        \method
        & \underline{6.8936}
        & \textbf{11.4650}
        & \underline{5.3805}
        & \textbf{5.1350}
        & \textbf{5.9505}
        & \textbf{3.9725}
        & \textbf{5.5959}
        & \textbf{3.8887}
        & \textbf{4.4748}
        & \textbf{10.4410}
        & -- \\

        \bottomrule
    \end{tabular}}
\end{table*}

Table~\ref{tab:overall} reports R@10 across all ten datasets. Complete R@5, R@10, N@5, and N@10 results are provided in Appendix~\ref{sec:appendix_full_results}.

Compared with ReSID, the strongest baseline on average, \methodsum improves mean R@10 by 9.95\% and outperforms it on all ten datasets. History-aware re-ranking further improves mean R@10 by 11.92\% over \methodsum\unskip. Overall, \method achieves the best performance on eight of the ten datasets and improves mean R@10 by 23.06\% over ReSID. The only exceptions where re-ranking slightly reduces R@10 are MI and IS, which also have the fewest effective re-ranking training instances (Table~\ref{tab:appx_reranker_data}).

\subsection{Complementary SID Views and ITV}
\label{sec:multiview_exp}

We first test whether the selected SID views provide complementary predictive evidence and whether cross-view interaction improves their joint modeling without collapsing view-specific predictions.
Table~\ref{tab:multiview_ablation} compares the corresponding modeling variants on BP and BPC, with dense refinement disabled to isolate the contributions.

Independent Generators train the three SID predictors separately and aggregate their item-level scores only after decoding.
Temporal-only jointly optimizes three view-specific streams with shared temporal modeling but no cross-view attention.
Input Mean Fusion collapses aligned view representations before sequence modeling.
ITV preserves separate view streams while alternating temporal and cross-view attention. The encoder depth is held fixed across variants: each predictor uses the same
number of Transformer blocks.

\begin{table*}[t]
    \centering
    \caption{Multi-view SID modeling and predictive complementarity on BP and BPC, with dense refinement disabled. Avg. Union Size is the mean number of unique items after merging three beam-50 decoder outputs. 1-view Share is the fraction of union-recalled targets retrieved by exactly one decoder.}
    \label{tab:multiview_ablation}
    \small
    \setlength{\tabcolsep}{3.0pt}
    \renewcommand{\arraystretch}{1.08}
    \begin{tabular*}{\textwidth}{@{\extracolsep{\fill}}lrrrrrr@{}}
        \toprule
        \multirow{2}{*}{Variant}
        & \multicolumn{4}{c}{R@10 (\%)}
        & \multirow{2}{*}{\shortstack{Avg.\\Union Size}}
        & \multirow{2}{*}{\shortstack{1-view Share\\among Union Hits (\%)}} \\
        \cmidrule(lr){2-5}
        & Behavior
        & Text
        & Graph
        & \methodsum
        & & \\
        \midrule
        \multicolumn{7}{c}{\textbf{BP}} \\
        \midrule
        Behavioral SID only
        & 4.3939 & -- & -- & -- & -- & -- \\
        Textual SID only
        & -- & 4.3992 & -- & -- & -- & -- \\
        Graph-based SID only
        & -- & -- & 3.4810 & -- & -- & -- \\
        \midrule
        Independent Generators
        & 4.3939 & 4.3992 & 3.4810 & 4.6037 & 98.21 & 39.0377 \\
        Temporal-only Encoder
        & 4.4192 & 4.3706 & 3.4984 & 4.6263 & 96.43 & 37.7568 \\
        Input Mean Fusion
        & 4.4605 & 4.4705 & 4.2554 & 4.5584 & 80.47 & 26.6954 \\
        \textbf{ITV Encoder}
        & \textbf{4.5544}
        & \textbf{4.5164}
        & \textbf{4.3120}
        & \textbf{4.6496}
        & 81.40
        & 27.2261 \\
        \midrule
        \multicolumn{7}{c}{\textbf{BPC}} \\
        \midrule
        Behavioral SID only
        & 3.6156 & -- & -- & -- & -- & -- \\
        Textual SID only
        & -- & 3.2921 & -- & -- & -- & -- \\
        Graph-based SID only
        & -- & -- & 2.9698 & -- & -- & -- \\
        \midrule
        Independent Generators
        & 3.6156 & 3.2921
        & 2.9698 & 3.7610
        & 98.83 & 37.1010 \\
        Temporal-only Encoder
        & 3.4171 & 3.1206
        & 2.8326 & 3.5525
        & 98.80 & 37.7136 \\
        Input Mean Fusion
        & 3.6743 & \textbf{3.5959}
        & \textbf{3.5993} & 3.7835
        & 83.65 & 26.9653 \\
        \textbf{ITV Encoder}
        & \textbf{3.7566} & 3.5851
        & 3.4514 & \textbf{3.8294}
        & 85.65 & 28.0088 \\
        \bottomrule
    \end{tabular*}
\end{table*}

Independent Generators reach 4.6037 and 3.7610 R@10 after aggregation on BP and BPC, respectively, exceeding every single-view generator on both datasets.
Because these models are trained independently, this gain directly establishes predictive complementarity among the selected SID views rather than an effect of parameter sharing or cross-view interaction.
Temporal-only yields a small additional gain on BP (4.6263) but falls below independent aggregation on BPC (3.5525), suggesting that joint parameterization alone does not consistently improve multi-view prediction.

Input Mean Fusion strengthens every individual decoder relative to the single-view generators on both datasets, but its aggregated R@10 falls below Independent Generators on BP (4.5584) and improves only slightly on BPC (3.7835).
ITV also increases agreement, but achieves the strongest aggregated R@10 on both datasets and retains slightly more distinct candidate evidence than Input Mean Fusion.
This suggests that explicit cross-view interaction is most effective when the view-specific prediction spaces are preserved rather than collapsed.

\subsection{Dense Refinement and LBF}
\label{sec:continuous_exp}

We examine whether dense representations provide additional predictive value beyond multi-view SIDs and how different fusion strategies affect their utilization.

\begin{table}[t]
    \centering
    \caption{Dense refinement on BP (R@10, \%). Early uses dense inputs from the start. LBF adds them after SID-only training. SID-only uses three-view ITV without dense inputs.}
    \label{tab:dense_lbf}
    \small
    \setlength{\tabcolsep}{1.7pt}
    \renewcommand{\arraystretch}{1.08}
    \begin{tabular*}{\columnwidth}{@{\extracolsep{\fill}}llccccc@{}}
        \toprule
        Dense & Training & Full
        & \shortstack{Dense\\Off}
        & \shortstack{SID\\Off}
        & \shortstack{Dense\\Shuffled}
        & \shortstack{SID\\Shuffled} \\
        \midrule
        None & SID-only
        & 4.6496 & -- & -- & -- & -- \\
        \midrule
        Text & Early
        & 4.5604 & 2.4969 & 3.8140 & 1.8191 & 3.5669 \\
        Text & LBF
        & \textbf{4.6895} & 4.6589 & 2.0541 & 4.4978 & 1.0853 \\
        \midrule
        Graph & Early
        & 4.1715 & 1.8411 & 3.6681 & 1.5434 & 3.6009 \\
        Graph & LBF
        & \textbf{4.7149} & 4.6003 & 3.0442 & 4.2734 & 1.4196 \\
        \midrule
        FAMAE & Early
        & 3.3465 & 0.4861 & 3.2573 & 0.9209 & 3.2733 \\
        FAMAE & LBF
        & \textbf{4.5810} & 4.5570 & 2.5855 & 4.2374 & 1.3483 \\
        \bottomrule
    \end{tabular*}
\end{table}

Table~\ref{tab:dense_lbf} evaluates recommendation performance and examines reliance on dense and historical SID inputs through removal and shuffling.
``Full'' denotes standard inference without intervention.
For ``Off'', we zero out either the dense residuals or historical SID embeddings at the model input.
For ``Shuffled'', we replace one pathway's entire input history with that of another user of the same history length, while keeping the other
pathway unchanged.
All interventions are performed at inference without retraining.

LBF outperforms Early introduction for all three representation families. The gain is modest for the independently pretrained textual representation and substantially larger for the graph and FAMAE representations learned from recommendation interactions. This suggests that the effectiveness of dense refinement depends on both the representation source and its introduction during training.

LBF improves how such dense information is utilized, but does not guarantee positive incremental value: the FAMAE variant recovers substantially from 3.3465 to 4.5810, yet remains below the SID-only reference of 4.6496. A plausible explanation is that FAMAE is trained with a history-conditioned next-item objective that is closely aligned with SID autoregressive prediction. This makes its dense signal highly accessible during optimization, while leaving less incremental information once the SID predictor is fully established.

The ``Off'' and ``Shuffled'' columns in Table~\ref{tab:dense_lbf} further reveal how the two input pathways are utilized.
Across all three representations, Early Fusion is much more sensitive to changes in dense inputs than in historical SIDs.
For example, with Graph dense, removing or shuffling dense inputs reduces R@10 from 4.1715 to 1.8411 or 1.5434, respectively, whereas removing or shuffling historical SIDs only reduces it to 3.6681 or 3.6009.
Moreover, the similar results under SID removal and shuffling, particularly for Graph and FAMAE, suggest that even misleading SID histories have little additional impact, consistent with limited reliance on SID information.

In contrast, LBF retains performance close to SID-only when dense inputs are removed, while removing or shuffling historical SIDs causes substantial degradation. Shuffling dense inputs also reduces performance, indicating that dense information contributes to prediction as well.
These results suggest that LBF preserves stronger SID-based predictive capability while effectively utilizing dense information for refinement.

To further assess the incremental value and stability of dense refinement, we conduct four-seed paired experiments on all ten datasets
(Appendix~\ref{app:multiseed_graph}).
Graph LBF achieves a higher mean R@10 than SID-only on every dataset, supporting a modest but consistent positive average contribution from graph-based dense refinement.

Appendix~\ref{sec:appendix_results} further compares the relative magnitudes of dense residuals and SID embeddings under Early and LBF training. 
Additional continuation controls (Appendix~\ref{app:generator_continuation}) show that extending Early Fusion or SID-only training does not achieve the performance of
Graph LBF, supporting the benefit of delayed dense refinement beyond training continuation.

\subsection{Complementary Ranking Views and LBF}
\label{sec:rerank_exp}

The generator provides SID-based matching evidence through decoder probabilities, beam ranks, and cross-view support, while the re-ranker adds a second ranking view by directly learning history-conditioned item-level relevance.
Table~\ref{tab:reranker_ablation} first tests whether the two ranking views are
complementary, and then evaluates LBF by comparing joint and staged training with the same two pathways.
All variants rank the same generated candidate sets.

\begin{table}[t]
    \centering
    \caption{Ranking on fixed candidate sets within each dataset. Item denotes history-conditioned relevance and SID denotes decoder evidence.}
    \label{tab:reranker_ablation}
    \small
    \setlength{\tabcolsep}{2pt}
    \renewcommand{\arraystretch}{1.08}
    \begin{tabular*}{\columnwidth}{@{\extracolsep{\fill}}lcccrr@{}}
        \toprule
        \multirow{2}{*}{Method}
        & \multicolumn{3}{c}{Configuration}
        & \multicolumn{2}{c}{R@10 (\%)} \\
        \cmidrule(lr){2-4}\cmidrule(l){5-6}
        & Item
        & SID
        & Training
        & BP
        & BPC \\
        \midrule
        \methodsum
        & No
        & Fixed
        & --
        & 4.7149
        & 3.9225 \\
        SID-only Fusion
        & No
        & Learned
        & --
        & 4.6716
        & 3.8610 \\
        Item-level Only
        & Yes
        & No
        & --
        & 4.4126
        & 4.0067 \\
        Joint Fusion
        & Yes
        & Learned
        & Joint
        & 4.7961
        & 4.4298 \\
        \textbf{\method}
        & Yes
        & Learned
        & LBF
        & \textbf{5.1350}
        & \textbf{4.4748} \\
        \bottomrule
    \end{tabular*}
\end{table}

The SID-evidence-only learned fusion performs similarly to fixed SumProb despite using a more flexible learned transformation of decoder evidence, showing that additional score modeling alone does not explain the final gain.
The item-level-only reranker is weaker than SumProb on BP but stronger on BPC, suggesting that neither ranking view uniformly dominates the other.
Joint Fusion reaches R@10 of 4.7961 on BP and 4.4298 on BPC, exceeding either isolated ranking view in both comparisons, a pattern consistent with predictive complementarity.

LBF further raises R@10 to 5.1350 and 4.4748 on BP and BPC, respectively, corresponding to relative gains of 7.07\% and 1.02\% over Joint Fusion with the same two information pathways.

A further two-by-two ablation (Appendix~\ref{app:reranker_factorial}) separates delayed evidence introduction from base-ranker freezing.
Delayed introduction provides the larger gain under both freezing policies, indicating that fusion timing is the main contributor to the observed improvement.

\begin{table*}[t]
    \centering
    \caption{SID views and re-ranking on BP without dense refinement. B, T and G denote behavioral, textual and graph SIDs. We use a beam size of 50 per decoder. Coverage (\%) measures how often their union contains the target. Avg. Union gives its mean size. The three decoder columns, SumProb and Re-rank report R@10 (\%). Bold marks the highest coverage and the best result for each ranking method.}
    \label{tab:appx_multiview}
    \small
    \setlength{\tabcolsep}{2.4pt}
    \renewcommand{\arraystretch}{1.08}
    \begin{tabular*}{\textwidth}{@{\extracolsep{\fill}}llrrrrrrr@{}}
        \toprule
        Variant
        & Views
        & Beh.
        & Text
        & Graph
        & Coverage
        & Avg. Union
        & SumProb
        & Re-rank \\
        \midrule
        Single & B
        & 4.3939 & -- & -- & 11.2248 & 50.00 & 4.3939 & 4.8580 \\
        Single & T
        & -- & 4.3992 & -- & 10.9751 & 50.00 & 4.3992 & 4.7748 \\
        Single & G
        & -- & -- & 3.4810 & 9.7360 & 50.00 & 3.4810 & 3.9684 \\
        \midrule
        ITV & B + T
        & 4.5684 & 4.5331 & -- & 13.7837 & 68.14 & \textbf{4.6576} & 5.0438 \\
        ITV & B + G
        & 4.4951 & -- & 4.2208 & 13.8722 & 69.63 & 4.5124 & 4.9745 \\
        ITV & T + G
        & -- & 4.4525 & 4.2454 & 13.8609 & 70.38 & 4.5198 & 4.8933 \\
        \midrule
        Independent & B + T + G
        & 4.3939 & 4.3992 & 3.4810 & \textbf{16.4118} & 98.21 & 4.6037 & 4.8487 \\
        Temporal-only & B + T + G
        & 4.4192 & 4.3706 & 3.4984 & 16.2719 & 96.43 & 4.6263 & 4.9665 \\
        ITV & B + T + G
        & 4.5544 & 4.5164 & 4.3120 & 15.3144 & 81.40 & 4.6496 & \textbf{5.0604} \\
        \bottomrule
    \end{tabular*}

\end{table*}

\paragraph{How do different SID views affect generation and re-ranking?}
Table~\ref{tab:appx_multiview} extends the analysis in Section~\ref{sec:multiview_exp} by examining different SID-view combinations and generator architectures on BP. We disable dense refinement and apply the same history-aware re-ranking architecture and LBF procedure to each generator's candidates.

Increasing the number of SID views broadens candidate coverage and raises the performance upper bound of downstream re-ranking. However, greater diversity in decoder predictions does not necessarily translate into better recommendation performance, as the re-ranker also relies on the quality of their predictive evidence. Among the three-view generators, Independent Generators produce the largest candidate union and achieve the highest target coverage, whereas ITV achieves the best performance across all three individual decoders, SumProb, and final re-ranking. By enabling cross-view information sharing while preserving view-specific prediction spaces, ITV strengthens individual decoders and provides more informative predictive evidence for downstream re-ranking.

Across all nine configurations, history-aware re-ranking consistently outperforms SumProb, with relative R@10 improvements ranging from 5.32\% to 14.00\%. These gains demonstrate the complementary value of history-conditioned item-level relevance across different SID-view combinations and generator architectures.

\paragraph{Where does the ranking complementarity come from?}
To understand why the two ranking views are complementary, we stratify test
instances whose targets appear in the generated candidate set by the number of
SID decoders that retrieve the target.
Table~\ref{tab:target_support_reranking} reports the number of targets ranked in
the Top-10 within each support group.

\begin{table*}[t]
    \centering
    \caption{
    Re-ranking performance conditioned on SID-view support on BP.
    \#Inst. is the number of test instances whose target is retrieved by exactly
    one, two, or all three SID decoders.
    Each method column reports the number of these targets ranked in the Top-10.
    Joint Fusion trains the two ranking pathways jointly from scratch.
    }
    \label{tab:target_support_reranking}
    \small
    \setlength{\tabcolsep}{4.5pt}
    \renewcommand{\arraystretch}{1.08}
    \begin{tabular*}{\textwidth}{@{\extracolsep{\fill}}lrrrrrr@{}}
        \toprule
        SID Support
        & \#Inst.
        & \methodsum
        & SID-only Fusion
        & Item-level Only
        & Joint Fusion
        & \method \\
        \midrule

        One view
        & 6,352
        & 9
        & 15
        & \textbf{923}
        & 62
        & 247 \\

        Two views
        & 4,973
        & 206
        & 187
        & \textbf{969}
        & 348
        & 578 \\

        Three views
        & 11,737
        & 6,866
        & 6,814
        & 4,735
        & 6,793
        & \textbf{6,887} \\

        \bottomrule
    \end{tabular*}
\end{table*}

The two ranking views exhibit sharply different strengths across these support regimes. Although multiple SID decoders provide broader candidate coverage, ranking based solely on SID evidence recovers relatively few targets in the one- and two-view groups. SID-based matching is strongest when the target is retrieved by all three decoders. History-conditioned item-level relevance behaves differently: it can promote a candidate directly from its compatibility with the user's interaction history, and is therefore particularly effective when SID support is sparse. The item-level-only ranker consequently recovers far more Top-10 targets in the one- and two-view groups, despite being weaker than \methodsum overall.

The different strengths of the two ranking views demonstrate their complementary value. Although Joint Fusion has access to both pathways, its hit distribution remains closer to that of SID-based ranking, with relatively limited gains in the one-view group. This suggests that joint training does not fully exploit the complementary value of item-level relevance. The readily available SID matching evidence can dominate joint training before the history-conditioned ranking function is sufficiently established, leading the model to overlook complementary item-level information.

LBF changes this balance. Notably, 415 of the 509 additional Top-10 hits obtained by LBF over Joint Fusion (81.5\%) come from the one- and two-view support groups. Thus, most of the LBF gain arises precisely where SID-based matching evidence is sparse and the complementary history-conditioned ranking view has the greatest opportunity to contribute.
By establishing the item-level ranker before introducing SID-based matching
evidence, \method retains substantially more of the sparse-support capability of
the direct relevance view while still achieving the strongest result in the
three-view regime.
Compared with \methodsum, 610 of the 631 net additional Top-10 hits obtained by \method (96.7\%) come from the one- and two-view groups, demonstrating the benefit of re-ranking in exploiting complementary candidates retrieved by multiple SID decoders.

\begin{table}[t]
    \centering
    \caption{Balancing strategies on BP (test R@10, \%). All re-rankers use the same candidate sets. Bold marks the best result in each column.}
    \label{tab:balancing_comparison}
    \small
    \setlength{\tabcolsep}{3pt}
    \renewcommand{\arraystretch}{1.08}
    \begin{tabular*}{\columnwidth}{@{\extracolsep{\fill}}lrr@{}}
        \toprule
        Training strategy & Generator & Reranker \\
        \midrule
        Early Fusion & 4.1715 & 4.7961 \\
        Dense-path Dropout & 4.4445 & 5.0598 \\
        OGM-GE-adapted & 4.2781 & 4.7701 \\
        Stochastic Path Training & 4.2002 & 5.0078 \\
        UMT-adapted & 4.1555 & 5.0451 \\
        \midrule
        LBF (ours) & \textbf{4.7149} & \textbf{5.1350} \\
        \bottomrule
    \end{tabular*}
\end{table}

\paragraph{How does LBF compare with other balancing strategies?}
Tables~\ref{tab:dense_lbf} and~\ref{tab:reranker_ablation} compare LBF with joint training. We next ask whether other ways of balancing the two pathways yield similar gains. Table~\ref{tab:balancing_comparison} compares four alternatives on BP. Early Fusion corresponds to early graph refinement in Table~\ref{tab:dense_lbf} and Joint Fusion in Table~\ref{tab:reranker_ablation}. All re-ranking strategies use the same candidate sets and corresponding decoder evidence from a fixed generator.

\noindent\textbf{Dense-path Dropout.} During training, we randomly disable the supplementary pathway, which supplies dense representations in generation and decoder evidence in re-ranking. We use both pathways at inference.

\noindent\textbf{OGM-GE-adapted.} Following~\citet{peng2022ogm}, we estimate each pathway's contribution from the probability it assigns to the target when used alone. We attenuate the gradients of parameters specific to the dominant pathway and inject Gaussian noise. We leave the gradients of shared prediction parameters unchanged.

\noindent\textbf{Stochastic Path Training.} Inspired by the alternating unimodal adaptation of~\citet{zhang2024mla}, we sample three input configurations with equal probability. We use the base pathway alone, the supplementary pathway alone, or both together. All three configurations share the same task loss. We enable both pathways at inference.

\noindent\textbf{UMT-adapted.} Following~\citet{du2023umt}, we train two single-path teachers for each stage. Generation uses SID-only and dense-only teachers, while re-ranking uses history-only and evidence-only teachers. We freeze the teachers and train a student from scratch with both inputs. The student minimizes the task loss plus the mean squared error between each pathway's features and those of its corresponding teacher.

As shown in Table~\ref{tab:balancing_comparison}, LBF achieves the highest R@10 in both generation and re-ranking among all tested strategies.

\section{Conclusion}
In this work, we investigate how to effectively utilize complementary item information in SID-based generative recommendation. To address the limited relational expressiveness of a single SID space and the loss of fine-grained information through quantization, we propose \method, which directly utilizes multiple SID views and dense item representations through collaborative modeling, independent generation, and history-aware re-ranking. To further improve the utilization of complementary information, we introduce LBF, a training strategy that establishes complementary predictive capabilities before incorporating more readily exploitable signals. Extensive experiments across ten public datasets demonstrate the effectiveness of \method, while controlled experiments and analyses further validate the benefits of its model architecture and training strategy. Our findings highlight that the benefits of richer item information depend not only on what information is introduced, but also on how it is modeled and when it is incorporated during training.

\bibliography{references/references}
\bibliographystyle{ACM-Reference-Format}

\appendix
\begin{table*}[p]
    \centering
    \captionsetup{font=small}
    \caption{Full recommendation results (\%). Datasets: MI = Musical Instruments, VG = Video Games, IS = Industrial \& Scientific, BP = Baby Products, ACS = Arts, Crafts \& Sewing, SO = Sports \& Outdoors, TG = Toys \& Games, HH = Health \& Household, BPC = Beauty \& Personal Care, and BK = Books. All sequential baselines use item-side information, as in Table~\ref{tab:overall}. The best result is in \textbf{bold}, and the second-best is \underline{underlined}.}
    \label{tab:appx_full_results}
    \small
    \setlength{\tabcolsep}{1.5pt}
    \renewcommand{\arraystretch}{1.08}

    \textbf{(A) MI / VG / IS / BP}\par\smallskip
    \begin{tabular*}{\textwidth}{@{\extracolsep{\fill}}l*{16}{c}@{}}
        \toprule
        Method & \multicolumn{4}{c}{MI} & \multicolumn{4}{c}{VG} & \multicolumn{4}{c}{IS} & \multicolumn{4}{c}{BP} \\
        \cmidrule(lr){2-5}\cmidrule(lr){6-9}\cmidrule(lr){10-13}\cmidrule(lr){14-17}
        & R@5 & R@10 & N@5 & N@10 & R@5 & R@10 & N@5 & N@10 & R@5 & R@10 & N@5 & N@10 & R@5 & R@10 & N@5 & N@10 \\
        \midrule
        HGN            & 2.8679 & 4.6886 & 1.8345 & 2.4192 & 3.3068 & 5.4091 & 2.1226 & 2.7972 & 1.9186 & 3.2148 & 1.2170 & 1.6334 & 1.6916 & 2.7780 & 1.0849 & 1.4326 \\
        SASRec         & 3.9682 & 6.3905 & 2.4796 & 3.2572 & 5.3213 & 9.1364 & 2.9451 & 4.1721 & 3.3332 & 5.3782 & 1.8483 & 2.5030 & 2.5682 & 4.2475 & 1.5675 & 2.1066 \\
        BERT4Rec       & 3.7673 & 6.1357 & 2.4084 & 3.1691 & 5.3690 & 8.7932 & 3.3686 & 4.4675 & 2.9644 & 4.8756 & 1.8612 & 2.4761 & 2.4052 & 3.8952 & 1.5457 & 2.0238 \\
        \SthreeRec     & 3.7972 & 6.1085 & 2.4234 & 3.1669 & 5.1600 & 8.4322 & 3.2577 & 4.3104 & 2.7360 & 4.4140 & 1.6871 & 2.2266 & 2.3656 & 3.8595 & 1.5203 & 1.9990 \\
        \midrule
        TIGER          & 3.8476 & 5.9190 & 2.5134 & 3.1800 & 5.6890 & 8.8383 & 3.7351 & 4.7494 & 2.9723 & 4.6028 & 1.9190 & 2.4422 & 2.5622 & 4.0583 & 1.6925 & 2.1728 \\
        LETTER         & 4.0642 & 6.2282 & 2.6852 & 3.3796 & 5.9173 & 9.1442 & 3.8935 & 4.9278 & 3.0732 & 4.8166 & 1.9747 & 2.5363 & 2.6075 & 4.1582 & 1.7122 & 2.2088 \\
        EAGER          & 3.2678 & 5.2274 & 2.0965 & 2.7261 & 5.4712 & 8.6333 & 3.5659 & 4.5825 & 2.5171 & 4.0567 & 1.6298 & 2.1247 & 1.9895 & 3.3053 & 1.2611 & 1.6826 \\
        ETEGRec        & 3.7236 & 5.7880 & 2.4400 & 3.1049 & 5.5838 & 8.6875 & 3.6657 & 4.6612 & 2.5092 & 3.9300 & 1.6615 & 2.1176 & 2.2865 & 3.6881 & 1.5107 & 1.9608 \\
        LIGER          & 4.2406 & 6.6107 & 2.7350 & 3.4983 & 6.0745 & 9.6052 & 3.9031 & 5.0382 & 3.0791 & 4.9808 & 2.0016 & 2.6117 & 2.6474 & 4.1988 & 1.6968 & 2.1929 \\
        ReSID          & 4.1742 & 6.4465 & 2.7348 & 3.4643 & 5.9736 & 9.2664 & 3.9552 & 5.0147 & 3.4036 & 5.1173 & 2.1760 & 2.7260 & 2.8452 & 4.4072 & 1.8636 & 2.3647 \\
        \midrule
        \methodsum     & \underline{4.4432} & \textbf{6.9530} & \underline{2.9195} & \underline{3.7291} & \underline{6.3773} & \underline{9.9313} & \underline{4.1887} & \underline{5.3314} & \textbf{3.4472} & \textbf{5.4181} & \textbf{2.2148} & \textbf{2.8507} & \underline{3.0236} & \underline{4.7149} & \underline{1.9945} & \underline{2.5376} \\
        \method        & \textbf{4.5166} & \underline{6.8936} & \textbf{2.9733} & \textbf{3.7382} & \textbf{7.8271} & \textbf{11.4650} & \textbf{5.3754} & \textbf{6.5483} & \underline{3.4195} & \underline{5.3805} & \underline{2.1799} & \underline{2.8096} & \textbf{3.4477} & \textbf{5.1350} & \textbf{2.3363} & \textbf{2.8779} \\
        \bottomrule
    \end{tabular*}
    \par\medskip

    \textbf{(B) ACS / SO / TG}\par\smallskip
    \begin{tabular*}{\textwidth}{@{\extracolsep{\fill}}l*{12}{c}@{}}
        \toprule
        Method & \multicolumn{4}{c}{ACS} & \multicolumn{4}{c}{SO} & \multicolumn{4}{c}{TG} \\
        \cmidrule(lr){2-5}\cmidrule(lr){6-9}\cmidrule(lr){10-13}
        & R@5 & R@10 & N@5 & N@10 & R@5 & R@10 & N@5 & N@10 & R@5 & R@10 & N@5 & N@10 \\
        \midrule
        HGN            & 1.6609 & 2.7142 & 1.0699 & 1.4086 & 1.2134 & 1.9707 & 0.7781 & 1.0209 & 1.1877 & 1.9291 & 0.7451 & 0.9829 \\
        SASRec         & 2.7452 & 4.6368 & 1.5683 & 2.1764 & 1.9708 & 3.1899 & 1.2175 & 1.6090 & 2.4299 & 4.0110 & 1.2687 & 1.7782 \\
        BERT4Rec       & 2.7542 & 4.3878 & 1.7605 & 2.2859 & 1.7491 & 2.8641 & 1.1116 & 1.4696 & 2.2320 & 3.5623 & 1.3769 & 1.8050 \\
        \SthreeRec     & 2.6050 & 4.2022 & 1.6766 & 2.1896 & 1.8401 & 2.9693 & 1.1723 & 1.5352 & 2.0862 & 3.3820 & 1.2843 & 1.7013 \\
        \midrule
        TIGER          & 2.8534 & 4.4620 & 1.8685 & 2.3854 & 1.8022 & 2.7946 & 1.1906 & 1.5087 & 2.1413 & 3.2183 & 1.4147 & 1.7612 \\
        LETTER         & 2.9725 & 4.6396 & 1.9575 & 2.4938 & 1.8655 & 2.8844 & 1.2352 & 1.5620 & 2.2125 & 3.4012 & 1.4668 & 1.8497 \\
        EAGER          & 2.4005 & 3.7491 & 1.5513 & 1.9846 & 1.4549 & 2.3618 & 0.9536 & 1.2450 & 1.9077 & 2.8914 & 1.2709 & 1.5870 \\
        ETEGRec        & 2.4936 & 3.8885 & 1.6158 & 2.0628 & 1.4790 & 2.3611 & 0.9650 & 1.2483 & 1.7802 & 2.6966 & 1.1629 & 1.4574 \\
        LIGER          & 2.7776 & 4.3261 & 1.8052 & 2.3041 & 1.8363 & 2.8716 & 1.1986 & 1.5315 & 2.2332 & 3.4089 & 1.4483 & 1.8273 \\
        ReSID          & 3.1277 & 4.8498 & 2.0534 & 2.6055 & 2.0972 & 3.2309 & 1.3714 & 1.7366 & 2.6140 & 3.9247 & 1.7355 & 2.1574 \\
        \midrule
        \methodsum     & \underline{3.4559} & \underline{5.3648} & \underline{2.2732} & \underline{2.8879} & \underline{2.3297} & \underline{3.5769} & \underline{1.5439} & \underline{1.9453} & \underline{3.0415} & \underline{4.5406} & \underline{2.0042} & \underline{2.4867} \\
        \method        & \textbf{4.0926} & \textbf{5.9505} & \textbf{2.7897} & \textbf{3.3875} & \textbf{2.7171} & \textbf{3.9725} & \textbf{1.8735} & \textbf{2.2772} & \textbf{4.0875} & \textbf{5.5959} & \textbf{2.9001} & \textbf{3.3863} \\
        \bottomrule
    \end{tabular*}
    \par\medskip

    \textbf{(C) HH / BPC / BK}\par\smallskip
    \begin{tabular*}{\textwidth}{@{\extracolsep{\fill}}l*{12}{c}@{}}
        \toprule
        Method & \multicolumn{4}{c}{HH} & \multicolumn{4}{c}{BPC} & \multicolumn{4}{c}{BK} \\
        \cmidrule(lr){2-5}\cmidrule(lr){6-9}\cmidrule(lr){10-13}
        & R@5 & R@10 & N@5 & N@10 & R@5 & R@10 & N@5 & N@10 & R@5 & R@10 & N@5 & N@10 \\
        \midrule
        HGN            & 1.2372 & 2.0159 & 0.7811 & 1.0310 & 1.3651 & 2.1948 & 0.8797 & 1.1461 & 2.3055 & 3.9676 & 1.3807 & 1.9149 \\
        SASRec         & 1.7616 & 2.8745 & 1.0840 & 1.4418 & 2.0802 & 3.3985 & 1.2640 & 1.6878 & 3.6937 & 6.2910 & 2.0161 & 2.8546 \\
        BERT4Rec       & 1.6832 & 2.7350 & 1.0589 & 1.3965 & 1.9234 & 3.1184 & 1.2254 & 1.6095 & 3.3694 & 5.6425 & 1.9901 & 2.7223 \\
        \SthreeRec     & 1.6970 & 2.7416 & 1.0669 & 1.4029 & 1.9813 & 3.2168 & 1.2546 & 1.6521 & 3.8093 & 6.3910 & 2.0716 & 2.9042 \\
        \midrule
        TIGER          & 1.8022 & 2.7617 & 1.2133 & 1.5219 & 1.9198 & 2.9882 & 1.2547 & 1.5985 & 2.6537 & 4.0820 & 1.7114 & 2.1921 \\
        LETTER         & 1.8028 & 2.7704 & 1.2145 & 1.5257 & 2.0267 & 3.1513 & 1.3303 & 1.6912 & 3.0812 & 4.5707 & 2.0855 & 2.5643 \\
        EAGER          & 1.3761 & 2.2323 & 0.8893 & 1.1640 & 1.6434 & 2.6510 & 1.0712 & 1.3947 & 3.4163 & 4.9719 & 2.3433 & 2.8440 \\
        ETEGRec        & 1.4269 & 2.2890 & 0.9216 & 1.1984 & 1.7661 & 2.7418 & 1.1501 & 1.4632 & 1.7585 & 2.8423 & 1.1039 & 1.4519 \\
        LIGER          & 1.4426 & 2.3489 & 0.9218 & 1.2132 & 1.8661 & 3.0058 & 1.2000 & 1.5655 & 1.6055 & 2.5024 & 1.0366 & 1.3248 \\
        ReSID          & 2.0805 & 3.1703 & 1.3951 & 1.7453 & 2.3035 & 3.5733 & 1.5035 & 1.9120 & 5.2966 & 7.3707 & 3.6928 & 4.3612 \\
        \midrule
        \methodsum     & \underline{2.2381} & \underline{3.3861} & \underline{1.4977} & \underline{1.8666} & \underline{2.5704} & \underline{3.9225} & \underline{1.6867} & \underline{2.1213} & \underline{6.2282} & \underline{8.6569} & \underline{4.4039} & \underline{5.1857} \\
        \method        & \textbf{2.7095} & \textbf{3.8887} & \textbf{1.8822} & \textbf{2.2610} & \textbf{3.0963} & \textbf{4.4748} & \textbf{2.1334} & \textbf{2.5768} & \textbf{7.9548} & \textbf{10.4410} & \textbf{5.8557} & \textbf{6.6582} \\
        \bottomrule
    \end{tabular*}
\end{table*}
\clearpage

\section{Related Work}
\label{sec:appendix_related}

\subsection{Sequential Recommendation}

Sequential recommendation aims to learn users' evolving preferences from historical interaction sequences to predict future items. Early neural approaches use recurrent~\citep{gru4rec} and convolutional~\citep{caser} networks to model user behavior, while self-attention has become widely used to capture dependencies among items in a sequence. SASRec~\citep{sasrec} employs unidirectional self-attention to model historical interactions, BERT4Rec~\citep{bert4rec} learns contextualized item representations through bidirectional masked-item prediction, and \SthreeRec~\citep{s3rec} enhances sequence representations with multiple self-supervised pretraining tasks. HGN~\citep{hgn} takes a different approach, using hierarchical gating to capture users' long- and short-term interests. Despite differences in architectures and training objectives, these methods typically follow a similar prediction procedure: historical items are mapped to embeddings, a sequence model summarizes the user's current interests, and candidate items are scored according to their relevance to the resulting representation.

\subsection{SID-based Generative Recommendation}

SID-based generative recommendation represents items as short sequences of discrete tokens and directly generates target identifiers from user histories. Items with similar representations can share code tokens, enabling knowledge sharing across related items. Compositional codes also represent a large item catalog with a relatively small shared vocabulary, reducing the storage required for separate trainable item embeddings~\citep{tiger,liger}. TIGER~\citep{tiger} is a representative approach: it quantizes textual item representations into SIDs using RQ-VAE~\citep{rqvae}, trains an encoder--decoder model to autoregressively predict target SIDs, and generates recommendation candidates through beam search. Subsequent studies improve SID quality and its alignment with recommendation. CoST~\citep{cost} and LETTER~\citep{letter} explore improved quantization and learnable item tokenization, ETEGRec~\citep{etegrec} jointly optimizes the item tokenizer and generative recommender, and ReSID~\citep{resid} develops recommendation-oriented representation learning and quantization to improve information preservation and autoregressive predictability.

Beyond SID construction, another line of work uses multiple information sources to enrich the item relations captured by generative recommendation. EAGER~\citep{eager} models behavioral and semantic information with a shared encoder and separate decoders, using auxiliary tasks to promote collaboration between the two streams. MGR~\citep{mgr} studies how modality choices and fusion strategies affect generative recommendation, using modality alignment and fusion mechanisms to exploit complementary semantics. These studies highlight the importance of both preserving the characteristics of different sources and enabling interactions among them. \method focuses on jointly modeling independently constructed SID spaces: its ITV Encoder alternates within-view sequence modeling and cross-view information exchange, while view-specific representation streams and decoders allow each predictor to retain its own relational structure and benefit from complementary information in other views.

Other studies combine discrete generation with continuous representations to recover fine-grained item information and improve final ranking. LIGER~\citep{liger} unifies generative and dense retrieval, using continuous representations to strengthen candidate scoring. COBRA~\citep{cobra} cascades sparse SID and dense vector generation and combines generation probabilities with nearest-neighbor similarity during inference. In generative retrieval, LTRGR~\citep{ltrgr} further studies how ranking objectives can improve models trained with identifier-generation likelihood. These approaches demonstrate complementary roles for discrete codes, continuous representations, and relevance scoring. \method uses dense item representations as residual refinement for SID generation and introduces a history-aware re-ranker that combines direct item-level relevance with SID-based matching evidence.

\subsection{Learning Imbalance in Multimodal Models}
\label{app:related_imbalance}

Prior work on multimodal learning has investigated optimization imbalance, where different input modalities are not equally utilized during joint training.
\citet{wang2020gradientblending} show that modalities may overfit and generalize at different rates, and propose Gradient Blending to adjust their contributions.
\citet{wu2022greedy} characterize greedy learning, where models preferentially rely on one modality while underutilizing others, and propose balancing their conditional learning speeds.
To alleviate such imbalance, \citet{peng2022ogm} introduce on-the-fly gradient
modulation to regulate modality-specific optimization, \citet{zhang2024mla} propose alternating unimodal adaptation to reduce interference between modalities,
and \citet{du2023umt} employ unimodal teachers to preserve modality-specific feature learning.

LBF shares some underlying motivations with these studies but focuses on a specific training asymmetry: one input pathway may already encode information
learned from the training data that is closely aligned with the prediction target, while a complementary predictive capability must still be learned from scratch.
In generation, graph-based dense representations already capture collaborative information, whereas SID prediction from discrete histories must still
be learned.
In reranking, SID-based matching evidence is readily available from the trained generator, whereas history-conditioned item-level relevance must be learned.
Unlike approaches based on gradient modulation, alternating single-path training, or teacher distillation, LBF addresses this asymmetry through a simple training-order strategy: first establishing the complementary predictor and then introducing the readily exploitable signal for refinement.
Section~\ref{sec:rerank_exp} describes how we adapt these strategies to generation and re-ranking and compares them with LBF in Table~\ref{tab:balancing_comparison}.

\section{Additional Method Details}
\label{app:method_details}

This section provides the formulation and implementation details omitted from the main method section for clarity. We follow the notation of Section~\ref{sec:method} and describe the multi-view SID generation, candidate consolidation, and re-ranking objectives used by \method.

\subsection{SID Views and Autoregressive Generation}
\label{app:sid_generation}

For each view $v\in\mathcal{V}$, item $i$ is represented by an independently quantized Semantic ID
\begin{equation}
\label{eq:app_multiview_sid}
    \mathrm{SID}^{(v)}(i)
    =
    [c_{i,v,1},\ldots,c_{i,v,S}],
\end{equation}
where $S$ is the SID length and $c_{i,v,s}$ denotes the token at slot $s$ in view $v$. The codebooks are independent across views, so the same token index in two views does not imply shared semantics.

Given interaction history $\mathcal{H}_u$, decoder $D_v$ predicts the target SID autoregressively:
\begin{equation}
\label{eq:app_ar_generation}
    p_v\!\left(
        \mathrm{SID}^{(v)}(i^{+})
        \mid
        \mathcal{H}_u
    \right)
    =
    \prod_{s=1}^{S}
    p_v\!\left(
        c_{i^{+},v,s}
        \mid
        c_{i^{+},v,<s},
        \mathcal{H}_u
    \right),
\end{equation}
where $c_{i^{+},v,<s}=[c_{i^{+},v,1},\ldots,c_{i^{+},v,s-1}]$.
The training objective sums the token-level negative log-likelihood over SID slots and views, as given in Eq.~(\ref{eq:gen_loss}).

\paragraph{View instantiation.}
We instantiate three SID views using behavioral representations from FAMAE~\citep{resid}, textual representations from Sentence-T5~\citep{sentencet5}, and graph-based representations from Node2Vec~\citep{node2vec}. Each representation space is independently quantized with GAOQ~\citep{resid} to produce its own SID codebook. Details are provided in Section~\ref{sec:appendix_sid_construction}.

\paragraph{Multi-view SID input.}
For item $i_l$ at interaction position $l$, SID slot $s$, and view $v$,
the discrete input is
\begin{equation}
    x_{l,s,v}
    =
    e^{\mathrm{SID}}_v(c_{i_l,v,s})
    +
    e^{\mathrm{slot}}_s,
\end{equation}
where SID embedding tables are view-specific and
$e^{\mathrm{slot}}_s$ is shared across views.

\subsection{ITV Encoder Implementation}
\label{app:itv_details}

For a batch of histories, the discrete input is organized by interaction position, SID slot, and view. After combining the interaction-position and SID-slot dimensions, the encoder input has shape
\begin{equation}
\label{eq:app_itv_shape}
    H^{(0)}\in\mathbb{R}^{B\times T\times V\times d},
    \qquad T=LS,
\end{equation}
where $B$ is the batch size, $V=|\mathcal{V}|$, and $d$ is the hidden dimension.

The ITV encoder alternates temporal and view attention while preserving the view axis. For temporal attention, the view dimension is folded into the batch dimension,
\begin{equation}
    [B,T,V,d] \rightarrow [BV,T,d],
\end{equation}
and self-attention is applied separately to each view's SID sequence. For view attention, the temporal dimension is folded into the batch dimension,
\begin{equation}
    [B,T,V,d] \rightarrow [BT,V,d],
\end{equation}
and self-attention exchanges information across views at the same historical position and SID slot. The resulting sequence of operations follows the alternating pattern defined in Eq.~(\ref{eq:itv}). Each view-specific decoder then reads its corresponding view slice from the final encoder state.

\subsection{Dense Residual Pathway}
\label{app:dense_details}

Let $x_i\in\mathbb{R}^{d_x}$ denote the graph-based dense item
representation used for generator refinement.
For each SID slot $s$, we compute a slot-specific residual
\begin{equation}
\label{eq:app_dense_projection}
    r_{i,s}
    =
    \mathrm{RMSNorm}(W_sx_i+b_s).
\end{equation}
The residual is shared across SID views at the same slot and added to the discrete SID and slot embeddings (slot position encoding):
\begin{equation}
\label{eq:app_dense_input}
    h_{i,v,s}
    =
    e^{\mathrm{SID}}_v(c_{i,v,s})
    +
    e^{\mathrm{slot}}_s
    +
    r_{i,s}.
\end{equation}

Under LBF, Generator Stage~1 disables $r_{i,s}$ and learns the multi-view
SID predictor alone.
Generator Stage~2 initializes from the validation-selected Stage~1
checkpoint and activates the graph-based dense pathway.
Optimization details are provided in Section~\ref{sec:appendix_implement}.

\subsection{Candidate Consolidation and SID-Based Matching Evidence}
\label{app:candidate_consolidation}

\paragraph{Candidate consolidation.}
Each decoder $D_v$ returns $K=50$ SID sequences by beam search. Let $p_v(\mathbf{c}_{v,k}\mid\mathcal{H}_u)$ denote the autoregressive probability of the $k$-th returned sequence, as defined in Eq.~(\ref{eq:app_ar_generation}). We normalize these probabilities over the returned beams:
\begin{equation}
\label{eq:app_beam_normalization}
    \bar p_{v,k}
    =
    \frac{p_v(\mathbf{c}_{v,k}\mid\mathcal{H}_u)}
    {\sum_{r=1}^{K}p_v(\mathbf{c}_{v,r}\mid\mathcal{H}_u)}.
\end{equation}
Generated SID sequences are mapped back to item IDs, and invalid sequences are discarded. If the $k$-th beam from decoder $D_v$ maps to item $j$, we assign $p_v(j\mid\mathcal{H}_u)=\bar p_{v,k}$. Items not retrieved by $D_v$ receive a score of zero.

Let $\mathcal{C}^{v}_u$ denote the set of items retrieved by decoder $D_v$,
and let
\begin{equation}
\label{eq:app_candidate_union}
    \mathcal{C}_u
    =
    \bigcup_{v\in\mathcal{V}}
    \mathcal{C}^{v}_u
\end{equation}
be the merged candidate set.
After this mapping, predictions from different SID code spaces become
comparable at the item level.

A simple generator-only ranking rule aggregates the evidence assigned to the
same item across views:
\begin{equation}
\label{eq:app_sumprob}
    s_{\mathrm{SumProb}}(u,j)
    =
    \sum_{v\in\mathcal{V}}
    p_v(j\mid\mathcal{H}_u).
\end{equation}

SumProb aggregates view-specific scores at the item level, allowing candidates retrieved by multiple views to receive contributions from each supporting decoder.
Ranking $\mathcal{C}_u$ by $s_{\mathrm{SumProb}}$ gives the generator-only
ranking used in our ablations.

\paragraph{SID-based matching evidence.}
The learned re-ranker retains richer SID-based matching evidence than SumProb alone. For each user--candidate pair, we construct a 16-dimensional feature vector $f_{u,j}$ with three groups of features:

View-specific evidence (9 dimensions). For each decoder $D_v$, we include the beam-normalized item score $p_v(j\mid\mathcal{H}_u)$, the reciprocal rank $1/r_v(j)$, and a binary retrieval indicator. Here, $r_v(j)$ is the rank of the SID corresponding to item $j$ in the returned beam list, and the indicator equals one if the decoder retrieves item $j$. All three features are set to zero for unretrieved items.

Cross-view statistics (4 dimensions). We include the sum, maximum, and standard deviation of the three view-specific scores, and the number of views retrieving item $j$.

Decoder uncertainty (3 dimensions). We include the entropy of each decoder's normalized beam-score distribution. These values are shared across candidates for the same user.

A generation-evidence encoder (MLP) maps these features to
\begin{equation}
\label{eq:app_gen_evidence}
    g_{u,j}=f_{\mathrm{gen}}(f_{u,j}).
\end{equation}
This representation is combined with the history-conditioned item-level representation $z_{u,j}$ defined in Eq.~(\ref{eq:hist_repr}).

\subsection{History-Aware Re-Ranking and LBF Training}
\label{app:reranker_details}

\paragraph{History-conditioned item-level ranking.}
The re-ranker uses frozen Sentence-T5 textual item representations
for both historical items and candidates.
For each candidate $c\in\mathcal{C}_u$, we form the item sequence
$[i_1,\ldots,i_L,c]$.
Let $j_t=i_t$ for $t\leq L$ and $j_{L+1}=c$.
The input representation at each sequence position is

\begin{equation}
\label{eq:app_reranker_input}
    e_{u,c,t}
    =
    P_{\mathrm{hist}}(x^{\mathrm{text}}_{j_t})
    +
    e^{\mathrm{pos}}_t,
    \qquad
    t=1,\ldots,L+1,
\end{equation}

where $x^{\mathrm{text}}_{j_t}$ is the frozen textual item representation,
$P_{\mathrm{hist}}$ is a trainable projection, and
$e^{\mathrm{pos}}_t$ is the recency-aware positional embedding at position $t$.
The sequence
\[
    E_{u,c}
    =
    [e_{u,c,1},\ldots,e_{u,c,L+1}]
\]
is then processed by a Transformer encoder.
The hidden state at the candidate position defines the history-conditioned
item-level representation:

\begin{equation}
\label{eq:app_hist_repr}
    z_{u,c}
    =
    f_{\mathrm{hist}}(E_{u,c})_{L+1}.
\end{equation}

\paragraph{SID-based matching fusion.}
Let $g_{u,c}$ denote the SID-based matching representation constructed from the
multi-view decoder evidence in Section~\ref{app:candidate_consolidation}.
The two ranking views are combined additively in the scorer:
\begin{equation}
\label{eq:app_rerank_fusion}
    h_{u,c}
    =
    W_h z_{u,c}
    +
    b_h
    +
    W_g g_{u,c}.
\end{equation}
The remaining scoring layers $f_{\mathrm{score}}$ map $h_{u,c}$ to a scalar relevance score:
\begin{equation}
\label{eq:app_rerank_score}
    s(u,c)=f_{\mathrm{score}}(h_{u,c}).
\end{equation}

For a generated candidate set containing the target item $i^{+}$, both stages
use the same listwise softmax objective:
\begin{equation}
\label{eq:app_rank_loss}
    \mathcal{L}_{\mathrm{rank}}
    =
    -\log
    \frac{\exp s(u,i^{+})}
    {\sum_{c\in\mathcal{C}_u}\exp s(u,c)}.
\end{equation}
The target item is never manually inserted into the generated candidate set.
Training instances whose target is absent from $\mathcal{C}_u$ are excluded
from the ranking loss, whereas such instances remain misses during validation
and testing.

\paragraph{LBF for re-ranking.}
In Stage~1, we train the history-conditioned pathway and scorer using $h_{u,c}=W_hz_{u,c}+b_h$. In Stage~2, we freeze this base ranker and introduce the generation-evidence branch, yielding $h_{u,c}=W_hz_{u,c}+b_h+W_gg_{u,c}$. Only the generation-evidence encoder and adapter $W_g$ are optimized. The adapter $W_g$ is initialized to zero to preserve the base ranker's initial scores.

\section{Dataset Details}
\label{sec:appendix_dataset}

Following prior work~\citep{letter,eager,etegrec,resid}, we adopt the standard 5-core setting, removing users and items with fewer than five interactions. The remaining interactions are ordered chronologically for each user. The last interaction is used for testing, the second-to-last interaction for validation, and earlier interactions for training. Training examples are constructed using a sliding window with a maximum history length of 32.

We use the same structured item fields as ReSID~\citep{resid}, including the store identifier and three category levels. Items missing any required field are removed. Table~\ref{tab:appx_dataset} reports the statistics of the resulting datasets.

\begin{table}[t]
    \centering
    \caption{Statistics of the Amazon Reviews 2023 datasets.}
    \label{tab:appx_dataset}
    \small
    \setlength{\tabcolsep}{2pt}
    \renewcommand{\arraystretch}{1.08}
    \begin{tabular*}{\columnwidth}{@{\extracolsep{\fill}}lrrrr@{}}
        \toprule
        Dataset & \#Users & \#Items & \#Interactions & Density \\
        \midrule
        Musical Instruments & 57,359 & 23,742 & 490,522 & 0.036\% \\
        Video Games & 94,515 & 24,685 & 772,218 & 0.033\% \\
        Industrial \& Scientific & 50,886 & 25,142 & 394,989 & 0.031\% \\
        Baby Products & 150,642 & 35,024 & 1,189,171 & 0.023\% \\
        Arts, Crafts \& Sewing & 196,980 & 87,449 & 1,706,484 & 0.010\% \\
        Sports \& Outdoors & 409,309 & 151,411 & 3,333,753 & 0.005\% \\
        Toys \& Games & 431,411 & 156,537 & 3,652,250 & 0.005\% \\
        Health \& Household & 796,014 & 183,230 & 6,860,582 & 0.005\% \\
        Beauty \& Personal Care & 712,259 & 193,383 & 5,785,124 & 0.004\% \\
        Books & 775,503 & 485,218 & 8,680,494 & 0.002\% \\
        \bottomrule
    \end{tabular*}
\end{table}

\section{Compared Methods}
\label{sec:appendix_baseline}

We compare our framework with representative methods from two categories.

\noindent\textbf{(i) Item-ID-based Sequential recommenders.}
\begin{itemize}
    \item \textbf{HGN}~\citep{hgn} models users' short- and long-term interests through a hierarchical gating mechanism over historical interaction sequences.
    \item \textbf{SASRec}~\citep{sasrec} employs causal self-attention to capture sequential dependencies among historical interactions for next-item prediction.
    \item \textbf{BERT4Rec}~\citep{bert4rec} adopts bidirectional Transformer encoding and masked-item prediction to learn contextualized user representations.
    \item \textbf{\SthreeRec}~\citep{s3rec} enhances sequential recommendation through multiple self-supervised objectives followed by next-item fine-tuning.
\end{itemize}

\noindent\textbf{(ii) SID-based generative recommenders.}
\begin{itemize}
    \item \textbf{TIGER}~\citep{tiger} extracts textual item representations, quantizes them into Semantic IDs with RQ-VAE, and autoregressively generates the SID of the next item.
    \item \textbf{LETTER}~\citep{letter} proposes learnable item tokenization that incorporates hierarchical semantics, collaborative signals, and code-assignment diversity for generative recommendation.
    \item \textbf{EAGER}~\citep{eager} constructs semantic and behavioral identifiers separately and models them with a two-stream generative architecture.
    \item \textbf{ETEGRec}~\citep{etegrec} jointly optimizes item tokenization and downstream generative recommendation in an end-to-end framework.
    \item \textbf{ReSID}~\citep{resid} learns recommendation-oriented item representations and constructs SIDs that preserve task-relevant information while improving autoregressive predictability.
    \item \textbf{LIGER}~\citep{liger} combines SID-based generative candidate retrieval with dense sequential scoring for recommendation. It also augments the prediction with dense representations.
\end{itemize}

\section{Implementation Details}
\label{sec:appendix_implement}

\subsection{Representation and SID Construction}
\label{sec:appendix_sid_construction}

We use three types of item embeddings to construct the SID views: behavioral embeddings from FAMAE, textual embeddings from Sentence-T5-xxl, and graph-based embeddings from Node2Vec.

Each embedding space is independently quantized with GAOQ~\citep{resid} to produce a three-token SID. We use balanced hierarchical clustering and globally aligned code indices, with the same first- and second-level branching factors across views for each dataset. The third token distinguishes items sharing the same two-token prefix. Table~\ref{tab:appx_gaoq_codesizes} reports the dataset-specific code sizes.

\begin{table}[t]
    \centering
    \caption{Dataset-specific GAOQ code sizes $(b_1,b_2,b_3)$.}
    \label{tab:appx_gaoq_codesizes}
    \small
    \setlength{\tabcolsep}{3pt}
    \renewcommand{\arraystretch}{1.08}
    \begin{tabular*}{\columnwidth}{@{\extracolsep{\fill}}lclc@{}}
        \toprule
        Dataset & $(b_1,b_2,b_3)$ & Dataset & $(b_1,b_2,b_3)$ \\
        \midrule
        MI  & $(32,40,19)$ & SO  & $(128,128,10)$ \\
        VG  & $(32,64,13)$ & TG  & $(192,192,5)$ \\
        IS  & $(24,80,14)$ & HH  & $(50,512,8)$ \\
        BP  & $(32,64,18)$ & BPC & $(96,192,11)$ \\
        ACS & $(64,96,15)$ & BK  & $(256,256,8)$ \\
        \bottomrule
    \end{tabular*}
\end{table}

\paragraph{Behavioral representation.}
We use the FAMAE item representation from ReSID~\citep{resid}. FAMAE uses a two-layer Transformer with four attention heads, hidden size 128, FFN size 512, and dropout 0.1. It is trained with a multi-field masking objective over the item identifier, store identifier, and three category fields, yielding recommendation-oriented item embeddings.

\paragraph{Textual representation.}
We extract item text embeddings using the pretrained Sentence-T5-xxl encoder~\citep{sentencet5}. These embeddings provide the continuous representation space for the textual SID view.

\paragraph{Graph-based representation.}
We construct a directed item graph from users' interaction sequences in the training set. We add a forward edge for every ordered pair of items in each sequence and an additional reverse edge when their positional distance is at most five. We use inverse user frequency (IUF) weighting to reduce the influence of highly active users: user $u$ contributes $1/\log(1+m_u)$ to each such edge, where $m_u$ is the number of distinct items in the user's training sequence. An edge is retained only if it belongs to both its source node's top-100 outgoing edges and its destination node's top-100 incoming edges, ranked by weight. We then learn Node2Vec embeddings~\citep{node2vec} on this graph using dimension 512, walk length 40, 10 walks per node, context size 3, 10 negative samples, $p=2$, and $q=1$.

\subsection{Generator}

\begingroup
\emergencystretch=1em
The generator uses hidden size 128, FFN size 512, four attention heads, dropout 0.1, and the encoder order Temporal--View--Temporal--View. Each SID view has an independent autoregressive decoder.
\par
\endgroup

Generator Stage~1 is optimized with AdamW using batch size 2048, learning rate 0.005, weight decay $10^{-5}$, five warmup epochs, and cosine learning-rate decay. Training runs for at most 500 epochs. The checkpoint with the highest validation SumProb R@10 is selected.

Generator Stage~2 initializes from the selected Stage~1 checkpoint and activates three slot-specific projections for the graph-based representation. Stage~2 uses learning rate 0.001, three warmup epochs, and at most 200 additional epochs. The checkpoint is again selected by validation SumProb R@10. 
The main generator network remains trainable in
Stage~2, while the pretrained dense item representations
remain frozen.
Each decoder uses beam size 50 during candidate generation. 

\subsection{Reranker}

The candidate cache stores the union of the three beam-50 decoder lists. Historical items and candidates use frozen Sentence-T5 textual representations. The text projection uses dimensions $768\rightarrow256\rightarrow128$. The history-aware encoder contains two Transformer layers, four attention heads, and FFN size 256.

The base reranker is optimized with AdamW using batch size 256, learning rate 0.001, weight decay $10^{-5}$, and dropout 0.1 for at most 50 epochs. The checkpoint with the best validation R@10 is selected.

The generation feature encoder applies LayerNorm to the 16-dimensional feature vector, followed by a $16\rightarrow64$ linear layer, GELU activation, another LayerNorm, and dropout. The adapter projects the 64-dimensional feature representation into the first 256-dimensional hidden layer of the scorer. During the score-integration stage, all base-reranker parameters are frozen and only the generation feature encoder and adapter are optimized for at most 30 epochs using learning rate 0.001.

\subsection{Evaluation Metrics}
\label{sec:appendix_metrics}

\begingroup

Under the leave-one-out protocol, each evaluation instance has one ground-truth next item. Let $\mathcal{U}_{\mathrm{eval}}$ denote the evaluation users, $i_u^{+}$ the target item for user $u$, and $\hat{i}_{u,k}$ the item at rank $k$ in the recommendation list. Recall@$K$ measures the fraction of targets appearing in the Top-$K$ list:
\begin{equation}
\label{eq:app_recall}
    \mathrm{Recall}@K
    = \frac{1}{|\mathcal{U}_{\mathrm{eval}}|}
    \sum_{u\in\mathcal{U}_{\mathrm{eval}}}
    \mathbf{1}\!\left[i_u^{+}\in\{\hat{i}_{u,1},\ldots,\hat{i}_{u,K}\}\right].
\end{equation}
With one relevant item per instance, Recall@$K$ is equivalent to Hit Rate@$K$. NDCG@$K$ additionally discounts hits at lower ranks. Since the ideal DCG equals one in this setting, it is computed as
\begin{equation}
\label{eq:app_ndcg}
    \mathrm{NDCG}@K
    = \frac{1}{|\mathcal{U}_{\mathrm{eval}}|}
    \sum_{u\in\mathcal{U}_{\mathrm{eval}}}
    \sum_{k=1}^{K}
    \frac{\mathbf{1}[\hat{i}_{u,k}=i_u^{+}]}{\log_2(k+1)}.
\end{equation}
Here, $\mathbf{1}[\cdot]$ is the indicator function. We use $K\in\{5,10\}$ and report both metrics as percentages. The averages include all evaluation instances; targets absent from the generated candidate set contribute zero to both metrics.
\par
\endgroup

\subsection{Baseline Implementations}
\label{sec:appendix_baseline_implementation}

\begingroup

Baseline architectures and method-specific hyperparameters follow the corresponding papers and implementations.

\paragraph{E-stage and sequential baselines.}
HGN, SASRec, BERT4Rec, and \SthreeRec{} use the sequential-baseline setup of ReSID~\citep{resid}, retaining their respective architectures and learning objectives. Embeddings have dimension 128; the Transformer-based encoders use two layers, four attention heads, FFN size 512, and dropout 0.1. Item and side-information embeddings are combined by summation. Training uses AdamW with learning rate 0.001, weight decay $10^{-5}$, batch size 2048, and at most 500 epochs. \SthreeRec{} uses self-supervised pretraining followed by next-item fine-tuning. For the generative baselines, ReSID learns behavioral representations with FAMAE, while TIGER, LETTER, EAGER, and LIGER use Sentence-T5-xxl text embeddings where textual representations are required. EAGER retains its behavioral stream, and ETEGRec retains joint tokenizer--recommender learning.

\paragraph{Q-stage.}
ReSID applies GAOQ to FAMAE representations, using the dataset-specific branching factors described in Section~\ref{sec:appendix_sid_construction}. TIGER, LETTER, EAGER, ETEGRec, and LIGER retain their method-specific tokenization procedures and reported quantization settings. TIGER and LIGER use RQ-VAE; LETTER and ETEGRec use RQ-VAE-based tokenizers with their respective regularization and joint-learning objectives; EAGER uses hierarchical $k$-means to construct behavioral and textual SIDs.

\paragraph{G-stage and retrieval.}
Following ReSID's generative-baseline setup, the T5-style backbone uses four encoder layers, four decoder layers, hidden size 128, FFN size 512, four attention heads, and dropout 0.1, while preserving method-specific decoding branches and objectives. Optimization uses AdamW with learning rate 0.005, weight decay $10^{-5}$, cosine learning-rate decay, batch size 2048 (512 for LIGER), and at most 500 epochs. Beam search uses width 50. LIGER uses the same backbone and adds dense-representation modules following its original formulation~\citep{liger}. These modules are trained jointly with SID generation using its dense retrieval objective.
\par
\endgroup

\section{Full Results of Main Experiments}
\label{sec:appendix_full_results}

The main paper reports the compact R@10 comparison across all ten datasets. Table~\ref{tab:appx_full_results} reports the complete R@5, R@10, N@5, and N@10 results for the same methods as Table~\ref{tab:overall}. All sequential baselines use item-side information.

\section{Additional Results and Analyses}
\label{sec:appendix_results}

This section complements the main experiments with analyses that are useful for interpreting the proposed design. We provide additional results on dense refinement, complementary ranking evidence, and fusion training strategies, together with analyses of model design, component selection, and computational efficiency.

\subsection{Generator Training Controls}
\label{app:generator_continuation}

To distinguish the benefits of dense refinement from
those of continued training, we conduct two-stage
training comparisons on BP, as shown in
Table~\ref{tab:generator_continuation}.
Each strategy continues from its validation-best Stage~1
checkpoint using the same Stage~2 optimization settings
as LBF. Early Fusion retains dense inputs, SID-only
continues without dense inputs, and Graph LBF introduces
graph-based dense refinement in Stage~2.

\begin{table}[t]
    \centering
    \caption{Generator training controls on BP
    (test R@10, \%).}
    \label{tab:generator_continuation}
    \small
    \setlength{\tabcolsep}{5pt}
    \renewcommand{\arraystretch}{1.08}
    \begin{tabular}{@{}lrr@{}}
        \toprule
        Training strategy & Stage 1 & Stage 2 \\
        \midrule
        Early $\rightarrow$ Early
        & 4.1715 & 4.0650 \\
        SID-only $\rightarrow$ SID-only
        & 4.6496 & 4.6656 \\
        SID-only $\rightarrow$ Graph LBF
        & 4.6496 & \textbf{4.7149} \\
        \bottomrule
    \end{tabular}
\end{table}

Continuing Early Fusion does not improve performance,
while further training SID-only yields only a
small gain. In contrast, introducing graph-based
dense refinement after SID-only training achieves
the highest R@10. These results indicate that
continued training alone does not account for
the improvement obtained by LBF.

\subsection{Multi-Seed Evaluation of Dense Refinement}
\label{app:multiseed_graph}

To evaluate whether dense refinement provides
consistent incremental gains beyond SID-only
prediction, we conduct four-seed paired experiments
across all ten datasets.
For each random seed, we independently train
a SID-only generator and initialize Graph LBF
from its validation-best checkpoint.
Table~\ref{tab:multiseed_graph} reports the mean
test R@10 (\%) and sample standard deviation
over the four runs.

\begin{table}[t]
    \centering
    \caption{Four-seed comparison of SID-only
    and Graph LBF across ten datasets
    (test R@10, mean $\pm$ SD).}
    \label{tab:multiseed_graph}
    \small
    \setlength{\tabcolsep}{5pt}
    \renewcommand{\arraystretch}{1.08}
    \begin{tabular}{@{}lcc@{}}
        \toprule
        Dataset & SID-only & Graph LBF \\
        \midrule
        BP  & $4.6423\pm0.0121$ & $4.7169\pm0.0157$ \\
        BPC & $3.8289\pm0.0024$ & $3.9231\pm0.0035$ \\
        ACS & $5.2941\pm0.0114$ & $5.3746\pm0.0187$ \\
        VG  & $9.8620\pm0.0112$ & $9.9547\pm0.0216$ \\
        MI  & $6.8415\pm0.0387$ & $6.9507\pm0.0396$ \\
        IS  & $5.4043\pm0.0247$ & $5.4308\pm0.0458$ \\
        SO  & $3.4954\pm0.0066$ & $3.5840\pm0.0097$ \\
        TG  & $4.2877\pm0.0154$ & $4.5474\pm0.0119$ \\
        HH  & $3.3093\pm0.0423$ & $3.3862\pm0.0588$ \\
        BK  & $8.3574\pm0.0437$ & $8.6551\pm0.0590$ \\
        \bottomrule
    \end{tabular}
\end{table}

As shown in Table~\ref{tab:multiseed_graph},
Graph LBF achieves higher mean R@10 than SID-only
on all ten datasets.
These results provide cross-dataset, multi-seed
evidence that graph-based dense representations
can offer modest but consistent positive average
gains beyond the established SID predictor.

\subsection{Delayed Fusion and Freezing in Reranking}
\label{app:reranker_factorial}

We conduct a $2\times2$ ablation on BP to
separate the contributions of evidence introduction
timing and base-ranker freezing, as shown in
Table~\ref{tab:reranker_factorial}.
All configurations follow the corresponding
two-stage training settings described in
Appendix~\ref{app:reranker_details}.

\begin{table}[t]
    \centering
    \caption{Effects of delayed evidence
    introduction and freezing on BP
    (test R@10, \%).}
    \label{tab:reranker_factorial}
    \small
    \setlength{\tabcolsep}{5pt}
    \renewcommand{\arraystretch}{1.08}
    \begin{tabular}{@{}llr@{}}
        \toprule
        Evidence introduction & Base ranker & R@10 \\
        \midrule
        Early & Unfrozen & 4.7961 \\
        Early & Frozen & 4.8121 \\
        Delayed & Unfrozen & 5.0831 \\
        Delayed & Frozen & \textbf{5.1350} \\
        \bottomrule
    \end{tabular}
\end{table}

Delayed evidence introduction consistently
improves R@10 under both freezing policies.
The gain from delayed introduction is larger
than that from freezing, indicating that
fusion timing is the primary contributor
to the observed improvement in this experiment.

\subsection{Dense-to-SID Pathway Strength}

The main dense-refinement experiment in Table~\ref{tab:dense_lbf} shows that LBF
both improves the use of dense information and preserves a strong SID-only
predictor under the Dense-Off intervention.
We further examine whether Early and LBF training also produce different internal
allocations between the two input pathways.
Specifically, we measure
\begin{equation}
\label{eq:pathway_ratio}
    \rho_t
    =
    \frac{
        \mathbb{E}_{i,s}\left[\lVert r_{i,s}^{(t)}\rVert_2\right]
    }{
        \mathbb{E}_{i,v,s}\left[
        \lVert e^{\mathrm{SID}}_v(c_{i,v,s})\rVert_2
        \right]
    }.
\end{equation}
The ratio is computed before the dense residual and SID embedding are added and over non-padding SID tokens. It tracks the relative representation magnitudes of the two pathways.

\begin{figure*}[t]
    \centering
    \includegraphics[width=0.71\textwidth]{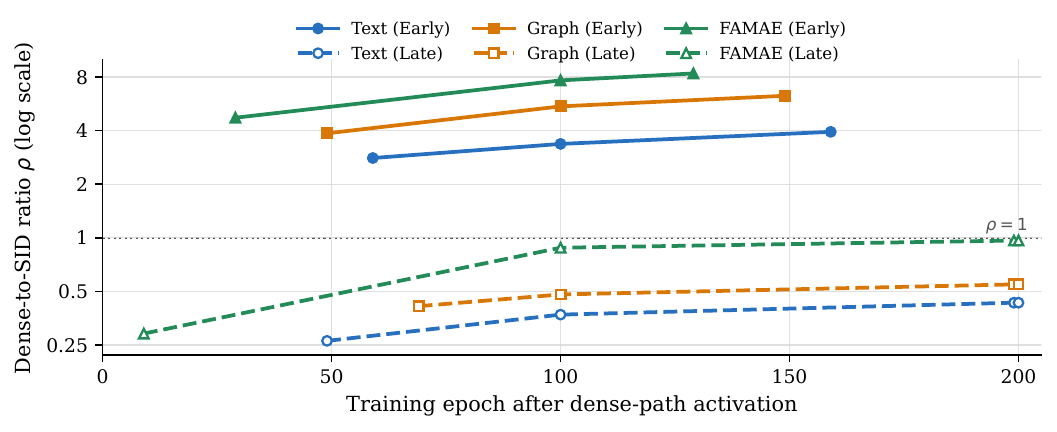}
    \caption{
    Dense-to-SID pathway ratios under Early and LBF dense-item refinement.
    Training progress is measured from the point at which the dense pathway is
    activated, and the vertical axis uses a logarithmic scale.
    }
    \label{fig:pathway_ratio}
\end{figure*}

Early and LBF training produce sharply separated pathway-strength trajectories.
At the validation-selected checkpoints, the Early ratios are 2.8067, 3.8625,
and 4.7263 for the textual, graph-based, and behavioral variants, whereas the
corresponding LBF ratios are only 0.2637, 0.4131, and 0.2899.
The separation is not a transient consequence of the activation point:
the Early ratios eventually increase to 3.9379, 6.2778, and 8.3806, while all
LBF ratios remain below one.

The Early models therefore end training with a dense pathway whose representation
magnitude exceeds that of the SID pathway, whereas LBF maintains the SID pathway
as the dominant base representation.
Notably, under Early training the ordering of pathway strength
(behavioral $>$ graph $>$ text) mirrors the ordering of Dense-Off degradation in
Table~\ref{tab:dense_lbf}.
This agreement between two different diagnostics is consistent with the view that
the more readily exploited dense pathway increasingly carries the prediction when
introduced from the beginning.
LBF produces a qualitatively different allocation: dense information remains an
additive refinement while the independently established SID predictor remains
strong.

\subsection{Re-Ranker Training Data Sufficiency}

Table~\ref{tab:appx_reranker_data} complements the BP and BPC re-ranking ablations in Table~\ref{tab:reranker_ablation} by showing how the two ranking views behave across all ten datasets.
The two re-ranking stages for a dataset use the same generated candidate sets.
A training instance is retained only when its target appears in the candidate
union; validation and test instances whose targets are absent remain misses in
the reported metrics.

\begin{table}[t]
    \centering
    \caption{
    Re-ranker data sufficiency and R@10 (\%).
    Retention is the fraction of original training instances whose targets occur
    in the candidate union.
    }
    \label{tab:appx_reranker_data}
    \footnotesize
    \setlength{\tabcolsep}{1.5pt}
    \renewcommand{\arraystretch}{1.08}
    \begin{tabular*}{\columnwidth}{@{\extracolsep{\fill}}lrrrrrr@{}}
        \toprule
        & \multicolumn{3}{c}{Training instances} & \multicolumn{3}{c}{R@10 (\%)} \\
        \cmidrule(lr){2-4}\cmidrule(l){5-7}
        Dataset & Original & Effective & Retention & \methodsum\unskip & History-only & \method\unskip \\
        \midrule
        MI  & 318,612   & 105,208   & 33.02\% & 6.9530 & 5.2920 & 6.8936 \\
        VG  & 489,224   & 246,269   & 50.34\% & 9.9313 & 9.6020 & 11.4650 \\
        IS  & 242,912   & 112,142   & 46.17\% & 5.4181 & 4.1378 & 5.3805 \\
        BP  & 737,966   & 191,518   & 25.95\% & 4.7149 & 4.4126 & 5.1350 \\
        ACS & 1,116,325 & 312,537   & 28.00\% & 5.3648 & 5.1042 & 5.9505 \\
        SO  & 2,108,189 & 407,564   & 19.33\% & 3.5769 & 3.4582 & 3.9725 \\
        TG  & 2,360,495 & 522,707   & 22.14\% & 4.5406 & 5.1732 & 5.5959 \\
        HH  & 4,475,471 & 619,306   & 13.84\% & 3.3861 & 3.5156 & 3.8887 \\
        BPC & 3,650,871 & 592,714   & 16.23\% & 3.9225 & 4.0067 & 4.4748 \\
        BK  & 6,359,670 & 1,735,124 & 27.28\% & 8.6569 & 9.3360 & 10.4410 \\
        \bottomrule
    \end{tabular*}
\end{table}

The relative strength of the two ranking views varies substantially across
datasets.
On TG, HH, BPC, and BK, the History-only ranker already exceeds the direct
generator, whereas the generator remains stronger on the other datasets.
This role reversal provides cross-dataset evidence that neither SID-based matching
nor history-conditioned item-level relevance uniformly dominates the other.
Except for MI and IS, the complete model outperforms both isolated views,
consistent with the two ranking functions providing complementary predictive
evidence rather than one simply replacing the other.
MI and IS are also the two datasets with the fewest effective re-ranker training
instances.
These results therefore indicate that the ranking views have dataset-dependent relative strength,
and learning a robust history-conditioned ranking function is sensitive to sufficient direct supervision.

\subsection{Additional Design Analyses}
\label{sec:appendix_design_analyses}

\begingroup

\paragraph{Dense projection sharing.}
Performance is relatively insensitive to the projection-sharing scheme.
The original slot-specific projection gives the best result at 4.7149, but the differences among the four variants are small.
Notably, making the projection view-specific provides no benefit, supporting our choice to share the continuous residual across SID views while allowing slot-specific adaptation.

\paragraph{Re-ranker input representations.}
Textual inputs achieve the highest re-ranking R@10 of 5.1350, compared with 4.6376 for graph-based inputs and 4.1895 for FAMAE inputs.
Interestingly, the preferred dense representation is stage-dependent: graph representations perform best as generator-side residual refinement (Table~\ref{tab:dense_lbf}), whereas textual representations are substantially stronger for direct history-conditioned re-ranking.
This suggests that representation utility depends on the predictive role in which it is used, rather than there being a single dense representation that uniformly dominates all pathways.
\par
\endgroup

\subsection{Generator-Side Efficiency}

Table~\ref{tab:appx_efficiency} compares ReSID$^{*}$, Independent
Generators, and \methodsum on BP using an NVIDIA L40S GPU, FP32 precision,
a batch size of 32. Measurements use 5 warm-up
iterations followed by 30 timed iterations over 8 batches.
ReSID$^{*}$ uses nine encoder layers and nine decoder layers to approximately
match the parameter count of \methodsum\unskip.

\begin{table}[!htbp]
    \centering
    \caption{Efficiency comparison under the same hardware environment.}
    \label{tab:appx_efficiency}
    \small
    \setlength{\tabcolsep}{2pt}
    \renewcommand{\arraystretch}{1.08}
    \begin{tabular*}{\columnwidth}{@{\extracolsep{\fill}}lrrr@{}}
        \toprule
        Model
        & \shortstack{Parameters\\(M)}
        & \shortstack{Training Time\\(ms/step)}
        & R@10 (\%) \\
        \midrule
        ReSID$^{*}$
        & 4.1499 & 62.44 & 4.2894 \\
        Independent Generators
        & 5.5588 & 90.28 & 4.6037 \\
        \methodsum
        & 4.2701 & 70.21 & 4.7149 \\
        \bottomrule
    \end{tabular*}

\end{table}

Compared with three independent generators, \methodsum uses 23.2\% fewer parameters and reduces training time per step by 22.2\%, while achieving higher R@10.
Compared with the parameter-matched ReSID$^{*}$, \methodsum uses only 2.9\% more parameters and 12.4\% more training time per step, while improving R@10 by 9.9\% relatively.
These results show that ITV obtains multi-view gains substantially more efficiently than maintaining three independent generators.
This comparison isolates generator-side cost and does not include the additional re-ranking stage.

\begin{table}[!htbp]
    \centering
    \caption{Dense projection sharing on BP.}
    \label{tab:appx_projection_sharing}
    \small
    \renewcommand{\arraystretch}{1.08}
    \begin{tabular}{@{}lr@{}}
        \toprule
        Projection sharing & R@10 (\%) \\
        \midrule
        Slot (original) & 4.7149 \\
        Shared & 4.7095 \\
        View & 4.6902 \\
        Slot $\times$ View & 4.6935 \\
        \bottomrule
    \end{tabular}
\end{table}

\begin{table}[!htbp]
    \centering
    \caption{Re-ranker input representations on BP.}
    \label{tab:appx_reranker_input_repr}
    \small
    \renewcommand{\arraystretch}{1.08}
    \begin{tabular}{@{}lr@{}}
        \toprule
        Input representation & R@10 (\%) \\
        \midrule
        Text & 5.1350 \\
        Graph & 4.6376 \\
        FAMAE & 4.1895 \\
        \bottomrule
    \end{tabular}
\end{table}

\FloatBarrier
\subsection{Representation and Quantizer Substitutions}
\label{app:component_substitution}

We select FAMAE, Sentence-T5, and Node2Vec to capture
behavioral and structured-field information, textual
semantics, and graph-based collaborative relationships,
respectively. GAOQ provides a consistent procedure
for constructing SIDs across different representation views.

To examine the dependence on these components,
we conduct representation and quantizer substitution
experiments on BP, as shown in
Table~\ref{tab:component_substitution}.

\begin{table}[!htbp]
    \centering
    \caption{
    Representation and quantizer substitutions on BP
    (test R@10, \%).
    G1: SID-only generator; G2: generator with LBF
    dense refinement; R1: history-only reranker;
    R2: reranker with decoder evidence.
    }
    \label{tab:component_substitution}
    \small
    \setlength{\tabcolsep}{3pt}
    \renewcommand{\arraystretch}{1.08}
    \begin{tabular}{@{}lrrrr@{}}
        \toprule
        SID views / Quantizer & G1 & G2 & R1 & R2 \\
        \midrule
        FAMAE+Text+Graph / GAOQ
        & 4.6496 & 4.7149 & 4.4126 & 5.1350 \\
        FAMAE+Text+BERT4Rec / GAOQ
        & 4.7268 & 4.7908 & 4.3520 & 5.1337 \\
        BERT4Rec+Text+SASRec / GAOQ
        & 4.6529 & 4.6702 & 4.3347 & 5.0777 \\
        BERT4Rec+Graph+SASRec / GAOQ
        & 4.4991 & 4.5258 & 4.3659 & 4.9972 \\
        FAMAE+Text+Graph / RQKMeans
        & 4.1928 & 4.2201 & 4.1522 & 4.7029 \\
        \bottomrule
    \end{tabular}
\end{table}

For BERT4Rec and SASRec, item representations are
constructed by concatenating item-ID and field
embeddings obtained through sequential training.
RQKMeans uses three residual KMeans levels with
256 centroids per level and an additional
deduplication token.
The generator is retrained for each SID configuration.

Across all tested configurations, G2 outperforms G1
and R2 outperforms R1, indicating that CVGR$^2$
can accommodate different representation sources
and quantization methods while retaining the
benefits of complementary information.

\end{document}